\documentclass[sigplan,10pt,nonacm]{acmart}
\usepackage{graphicx} 
\usepackage{amsmath}
\usepackage{tabularx}
\usepackage{graphicx}
\usepackage{subcaption}
\usepackage{placeins}
\usepackage{booktabs,multirow,array}
\usepackage{tikz}
\usetikzlibrary{arrows.meta}

\newcommand{\PROB}{\mathbb{P}}
\newcommand{\E}{\mathbb{E}}
\usepackage{comment} 

\setcopyright{none}
\renewcommand\footnotetextcopyrightpermission[1]{}

\title{Scan or Sort? Portable Run-Time Workspace Selection for Sparse Tensor Algebra}
\author{Linus Sheaff}
\affiliation{%
  \institution{Unaffiliated}
  \city{Edinburgh}
  \country{United Kingdom}}
\email{sheaff.linus@gmail.com}

\author{Shideh Hashemian}
\affiliation{%
  \institution{The University of Edinburgh}
  \city{Edinburgh}
  \country{United Kingdom}}
\email{shideh.hashemian@ed.ac.uk}

\author{Michael F.P. O'Boyle}
\affiliation{%
    \institution{The University of Edinburgh}
    \city{Edinburgh}
    \country{United Kingdom}}
\email{mob@inf.ed.ac.uk}

\author{Jackson Woodruff}
\affiliation{%
  \institution{The University of Edinburgh}
  \city{Edinburgh}
  \country{United Kingdom}}
\email{jackson.woodruff@ed.ac.uk}

\begin{document}

\begin{abstract}
Sparse linear algebra is critical to a wide range of fields, from machine learning to scientific simulations. 
Due to the compressed nature of sparse data formats, optimizing sparse kernels is inherently data-dependent.
In particular, algorithms that scatter values into sparse output matrices must choose among different \textit{workspace} strategies, each of which can perform significantly differently depending on the input. 
Selecting the optimal strategy is a time-consuming process that requires profiling for every new input.
In this paper we introduce COAST, a tool that automatically selects the optimal workspace strategy using simple, fast heuristics that can be evaluated at runtime for each new input. 
We benchmark COAST across multiple architectures, demonstrating that our heuristics can be tuned to new hardware and achieve an average speedup of  $2\times$ over TACO and 2.2$\times$ over MKL and achieves $92\%$ of the performance of an optimal oracle.
\end{abstract}

\maketitle
\section{Introduction}
\label{sec:intro}

Sparse matrix and tensor algebra is the foundation of graph analytics, graph neural networks, scientific simulation and sparse machine learning. 
Storing only the nonzeros in a compressed format allows a program to skip computations such as addition and multiplication by zero.  
However, a challenge arises when writing to sparse output. 
Compressed sparse data structures store nonzeros in sorted order, while many operations, sparse matrix multiplication (SpGEMM) chief among them, produce their contributions to a row in no particular order. 
Those contributions need to be collected and sorted before the compressed output can be written. 

The main approach for consolidating out-of-order writes for sparse outputs is to use a \textit{workspace}~\cite{gustavson,workspace:matlab,workspace:hash-based,workspace:hash-based-2,workspace:heap-based,speck}
.  
A workspace is a temporary data structure that holds writes until they are compressed into the final output. 
Workspaces come in two forms.  
Dense workspaces~\cite{gustavson} reserve a cell for every column and must do a full scan over them all to compress into the final output row; sparse workspaces~\cite{workspace:matlab} only record the columns that were written into but must sort them to write the final output rows.  
Alternatively, on some kernels, where the inputs are already in order, workspaces can be omitted. 
The choice between a dense and sparse workspace is critical for performance, and the runtime difference can exceed an order of magnitude. 

However, picking a workspace strategy is non-trivial as it depends on both the distribution of the data and the microarchitecture. 
For the exact same computation, the structure of the input data can change the best workspace choice, and in many applications this data is not available until runtime or may change dynamically during runtime. 
The microarchitecture of the machine may change the best choice, as cache reuse and branch prediction both have a large impact on which approach is fastest. 
A meaningful solution to this problem must be able to make low-overhead decisions based on input data at runtime and be portable across machines. 
Most sparse tensor compilers~\cite{taco, taco:autoscheduler, taco:DenseWS,spdistal} fix the workspace when the kernel is generated, which is cheap but blind to both the data and the machine.
Autotuners~\cite{waco,baco,autotuner2} adapt to both, but must compile and run every candidate for every new input.
Libraries~\cite{graphblas-paper,intel_mkl, nvidia_cusparse,torch,virtanen_scipy_2020,tensroflow} choose inside each call using hand-tuned thresholds and see only one operation at a time.

In this paper, we present COAST, a compiler for sparse linear algebra that chooses how to build each sparse output at runtime. It makes workspace decisions based on the shape of the input data using a cost model. This cost model is scaled by microbenchmarks on install to tailor it to each new machine it runs on. We make the following contributions:

\begin{itemize}
    \item A cost model for sparse kernels built from machine-dependent constants, measured once per machine on install by a microbenchmark.  
    \item Runtime kernel workspace-selection using these constants.  We do this for products, sums, and elementwise multiplication with a geometric mean overhead of 2.5\%, which enables end-to-end speedup. 
    \item An evaluation on real and dynamic workloads on two machines: COAST is 2$\times$ faster than TACO and 2.2$\times$ faster than MKL, reaches 92\% of the performance of an oracle that always picks the fastest candidate, and keeps its decision accuracy on a second machine after re-running only its microbenchmarks (Section~\ref{sec:eval}).
\end{itemize}

\section{Background and Motivation}
\label{sec:background}
This section describes the problems with writing to sparse output that workspaces set out to solve. 
We discuss the challenges associated with selecting a workspace and show why existing approaches cannot offer solutions to these challenges.

\subsection{The Sparse Output Challenge}
\label{sec:scattering}
\begin{figure}[t]
    \centering
    \begin{subfigure}[t]{0.49\linewidth}
    \includegraphics[width=0.8\textwidth]{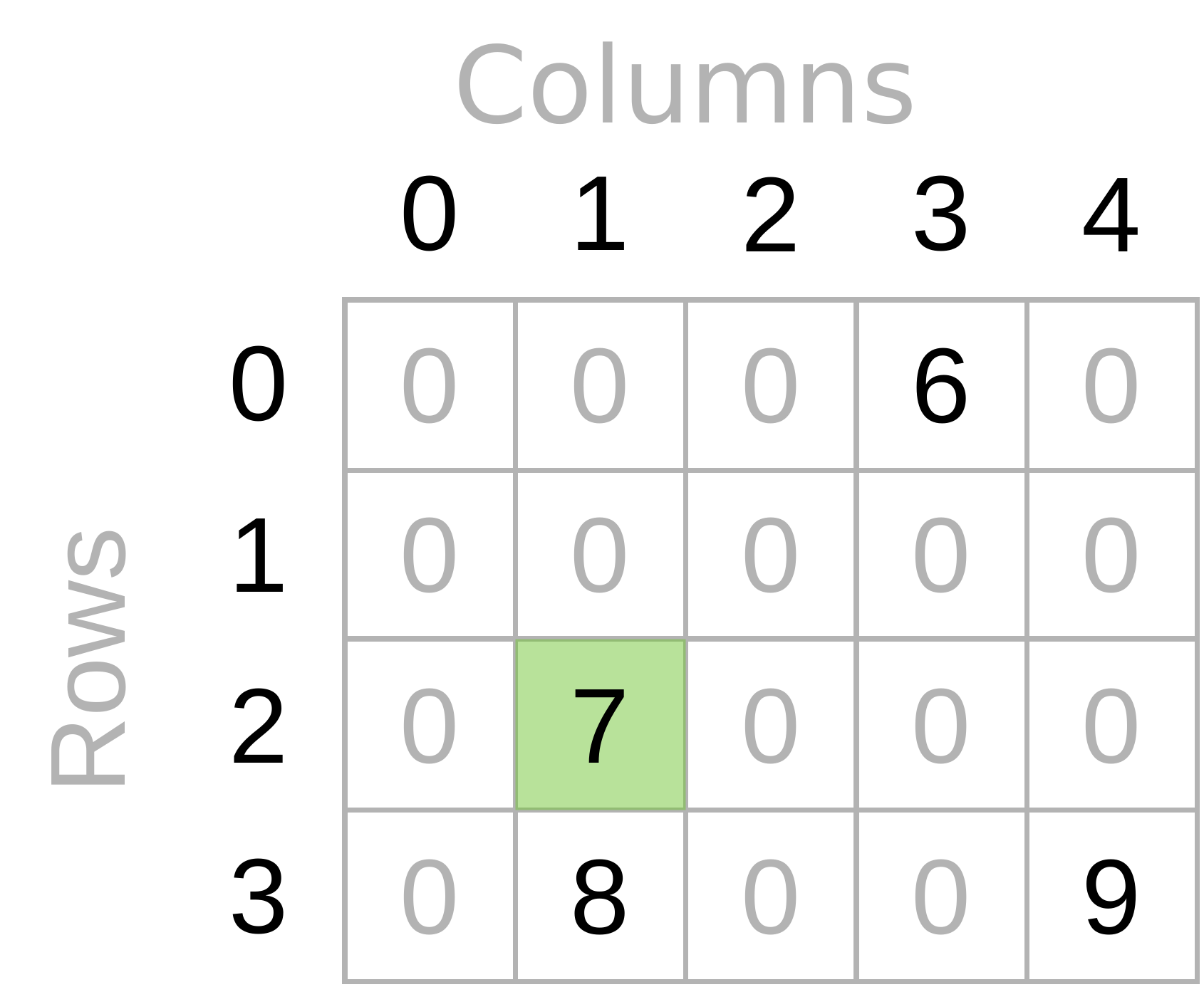}
    \caption{Sparse matrix A stored in dense representation.}
    \label{fig:dense_mat}
    \end{subfigure}
    \begin{subfigure}[t]{0.49\linewidth}
        \includegraphics[width=0.8\textwidth]{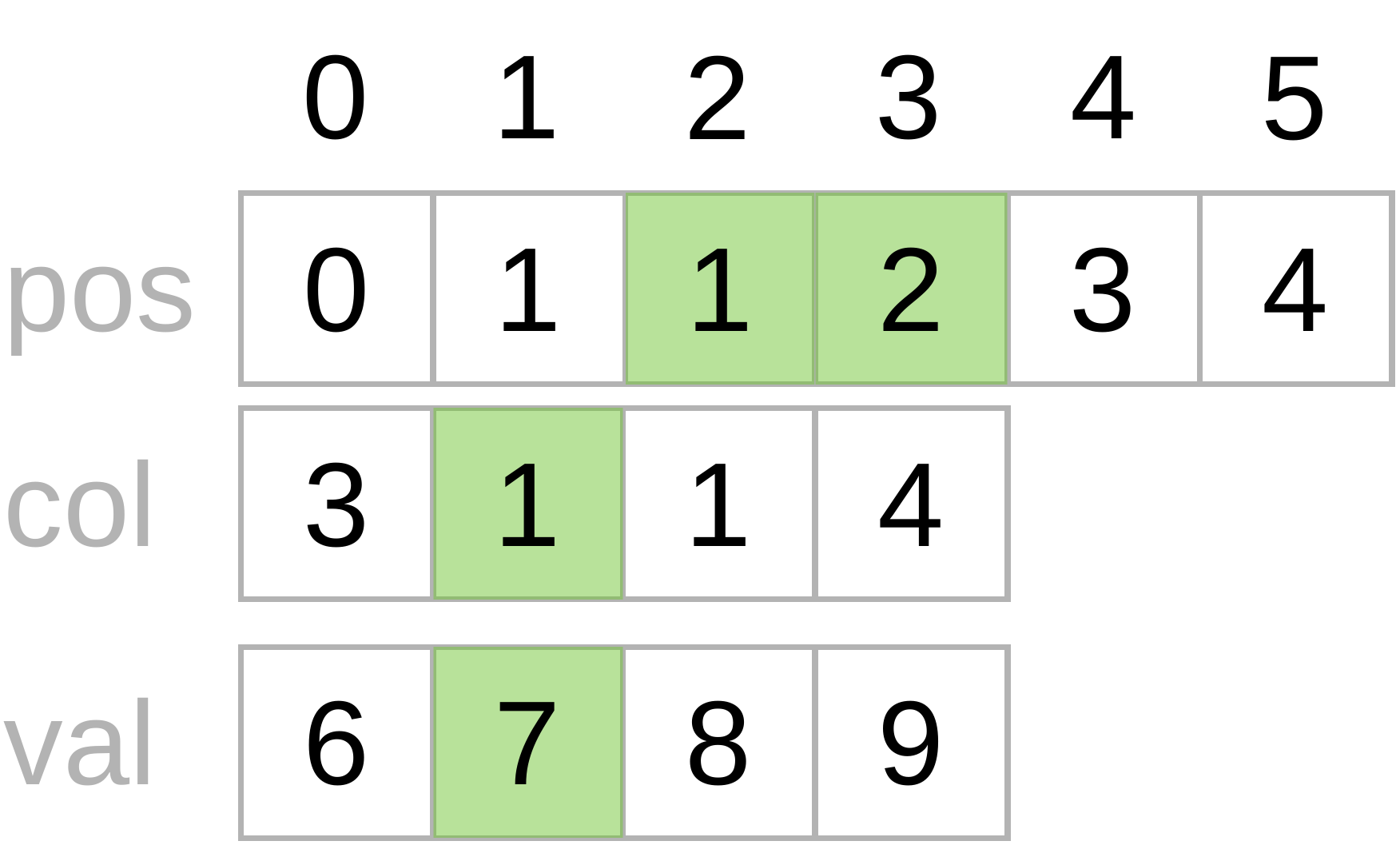}
        \caption{Sparse matrix A stored in Compressed Sparse Row (CSR).}
        \label{fig:csr_mat}
    \end{subfigure}
    \caption{Sparse matrix stored in dense and sparse representations.}
    \label{fig:sp_mat}
\end{figure}

Compressed sparse formats require ordering within their values, with poor random-access properties (see Figure~\ref{fig:sp_mat}).
A computation that produces its output in the sorted order can append each entry as it is computed, but inserting an entry anywhere else shifts every value after it. 
Many kernels cannot produce their output in order.  For example, in a matrix multiplication, contributions to a particular row arrive in no particular order.
Thus, contributions to sparse output must be collected and sorted before they can be compressed and written to the output. 

\subsection{Building a Sparse Output}
COAST builds a sparse output in one of three established ways. The first two are different forms of \textit{workspaces}.
Workspaces are temporary data structures that store (potentially out of order) writes before compressing them into the final output. 
They take two forms, dense and sparse. 
The third approach forgoes workspaces entirely, writing into the sparse output directly in order.   

\paragraph{Dense workspace.} One cell is allocated for every column of the output row, creating a dense representation of that row. 
Each contribution is added to its cell in constant time, requiring no bookkeeping. 
To write the compressed row, the kernel scans every cell and keeps the nonzero cells, in order. 
The scan visits every cell, reading all zeroes, so the cost is set by the matrix's dimensions. 
It pays off when output rows are relatively full.

\paragraph{Sparse workspace.} Gustavson's algorithm~\cite{gustavson} builds one output row at a time and records which columns that row has touched. 
To write the compressed row only the non-zero columns have to be visited, but they were recorded in arrival order and must be sorted first. 
The cost is set by the number of nonzeros in each output row and by how far from sorted they arrive, so it pays off when rows are sparse and a dense scan would mostly read zeros.

\paragraph{Direct Merge.} As every input is already in order, the kernel walks the inputs in step and emits each column as it reaches it, so no scattering occurs and no extra storage is needed. 
Each step compares the current position of every input, so its cost grows with the number of inputs. 

\subsection{The Challenge of Selecting an Approach}
\label{sec:why-costs}

\begin{figure}
    \centering
    \includegraphics[width=0.5\textwidth]{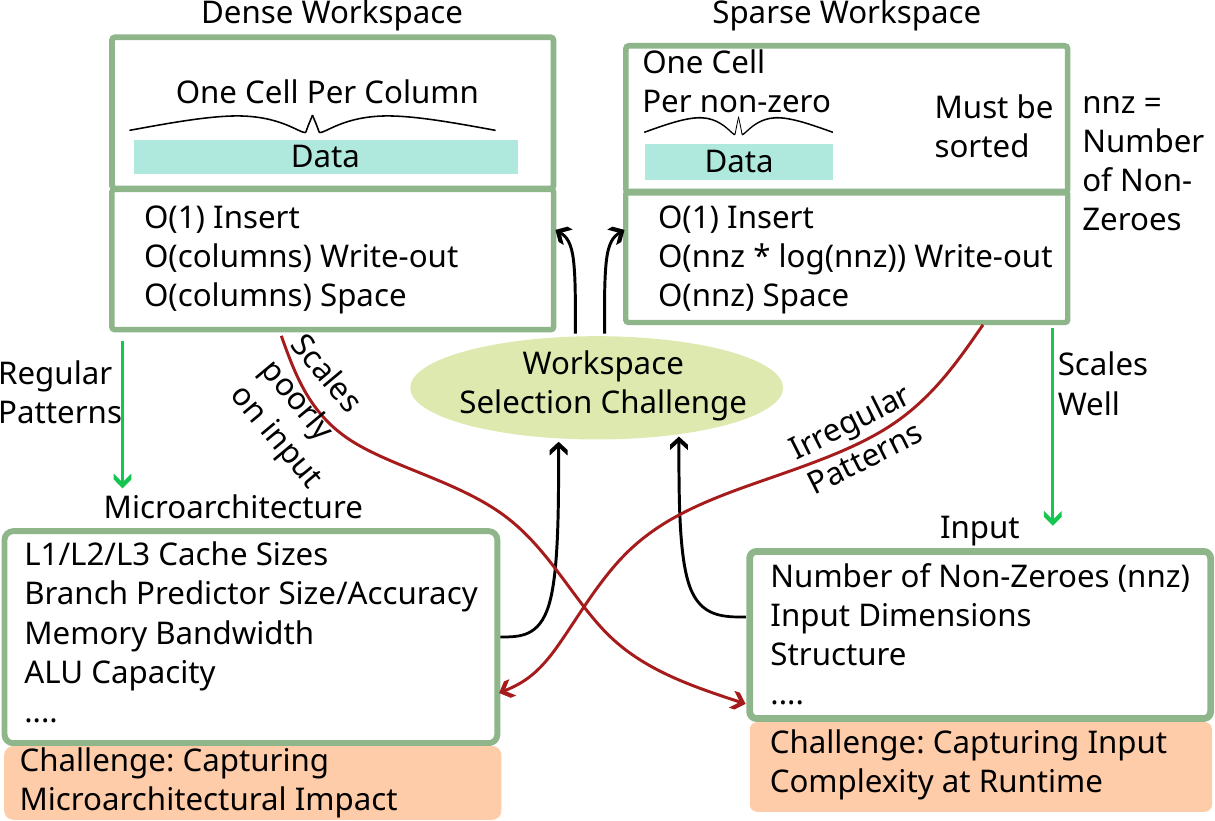}
    \caption{The workspace selection challenge.
    A dense workspace is regular: its branches are predictable and it runs at high instructions per cycle, but its work grows with the number of columns.
    A sparse workspace skips empty columns, but its irregular accesses cause branch mispredictions and cache misses.
    Which wins depends on both the input, known only at run time, and the microarchitecture.}
    \label{fig:motivation}
\end{figure}

Choosing the correct approach can make order of magnitude difference to the speed of the computation.  
For SpGEMM, using a sparse workspace instead of a dense one is $6780\times$ faster.
Using a different dataset over the same computation, a dense workspace over a sparse one was $35\times$ faster.
However, the choice for this can only be made at runtime in many workloads, and this choice is machine-dependent.

\subsubsection{Data Dependence} 
The dense workspace's cost is set by the width of the output, but the sparse workspace's is set by how many distinct columns each output row receives and how far from sorted they are when they arrive. 
In either case, the cost is a property of the output and thus can only be known exactly once the operation has been computed. 
However, completing a full symbolic pass over a computation at runtime is prohibitively expensive. 
Further simple summary statistic do not suffice; two inputs can share the same size and density yet favor different workspaces because the order that they arrive in is very different.
For example, rows whose contributions arrive nearly in order are cheap to sort however long they are, but a few very dense rows can dominate the sorting cost while barely changing the average. 

\subsubsection{Machine Dependence}
Different approaches place different stress on the hardware. 
A dense workspace scans its rows sequentially so its branches are predictable and it runs a high rate of instructions per cycle (IPC). 
However, its work grows with the number of columns, not with the number of nonzeros. 
A sparse workspace skips any empty columns, but its accesses are irregular and its branches depend on the structure of the data, so it suffers more branch mispredictions.
Direct merge maintains one pointer for each input, only advancing the pointers when they write to output. 
When operands overlap in their nonzeros, advancing these pointers is easy to predict. 
The approach that is fastest depends on microarchitectural features such as the cost of a branch misprediction or a cache miss, and the size of the cache itself, all of which vary from machine to machine.

\subsection{Limitations of Existing Approaches}
The workspace selection challenges mean that a useful system must be:
\begin{description}
    \item[Data Aware] choosing the fastest approach based on the structure of the data of the operands.
    \item[Computationally Cheap] deciding on every new input at a small fraction of the cost of the kernel it chooses.
    \item[Portable]  adapting to the microarchitecture of different machines without retraining.
\end{description}

Broadly there are three existing strategies: the pick a \textit{single approach} strategy, the \textit{hand-tuned library call}, and the \textit{autotuning} strategy.  None achieve all three properties we want to see in a system.

The single approach strategy is used by sparse tensor compilers like TACO, which fix the workspace when a kernel is generated.  This is computationally cheap and portable, but costs an order of magnitude when the data favors a different approach.

Hand-tuned libraries like GraphBLAS~\cite{graphblas-paper} already use simple heuristics to choose which workspace to use, with some awareness of the data.  However, these heuristics are not portable, and they optimize one operation at a time, so they are unable to optimize over fused computations.

An autotuner times the candidates on the input and machine at hand, so it is data-aware and portable. But it must compile and run every candidate for every new input, which costs far more than the kernel it is choosing. 

COAST addresses all three challenges.
It decides at run time from the data, using a cost model calibrated once per machine, for single operations and for every stage of a fused chain.
\section{COAST Overview}
\label{sec:overview}
\begin{figure*}[t]
    \centering
    \includegraphics[width=\linewidth]{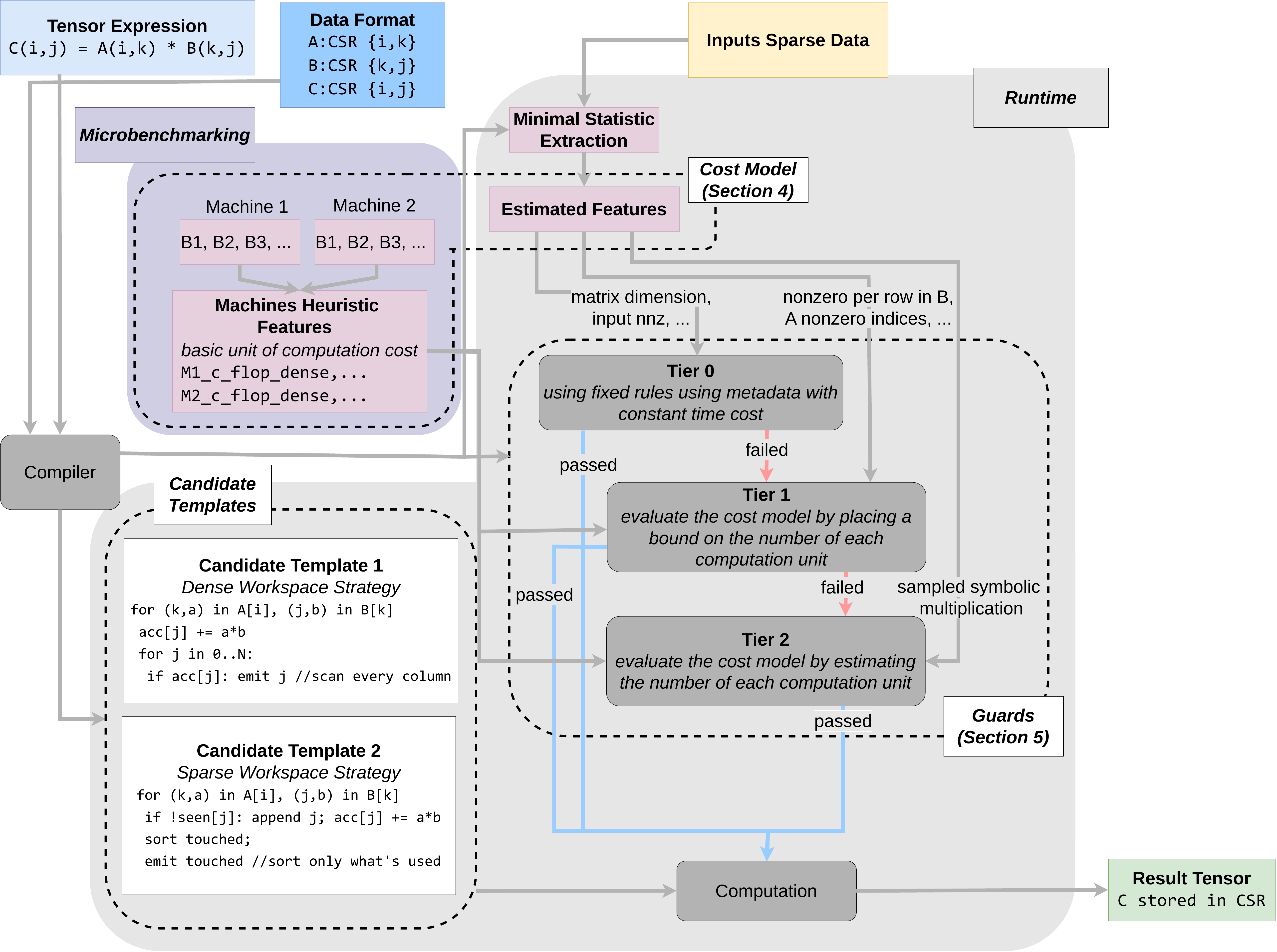}
\caption{COAST overview for $C_{ij}=A_{ik}\times B_{kj}$ computation where all matrices are stored in CSR format.}
\label{fig:overview}
\end{figure*}

The work that COAST does can be split into three sections. When the compiler is installed, when a program is compiled, and when the program runs. 
Figure~\ref{fig:overview} describes the entire system, with a running example of SpGEMM. 

\paragraph{Installation-time} To provide portability, COAST runs a suite of microbenchmarks once at install, which time the basic units of computation that its kernels are built from on that machine (Section~\ref{sec:microbenchmark}).
We call these units \emph{primitives} (Section~\ref{sec:primitives-counts}); their measured costs capture the effects of the machine's caches and branch predictor, and are the hardware-level building blocks of our cost model.

\paragraph{Compile-time} As input, COAST takes a tensor expression, specifying the computation, and data format, specifying the way tensor data are stored. 
COAST first splits the entire tensor expression it receives into single operations. 
Runs of products, runs of sums and element wise masks are then fused, delaying reconstruction of the tensor until the final operation. 
COAST then generates candidate templates for the computation, one for each operation and strategy.
It also emits a \textit{guard}: generated code that chooses between the candidate templates once the data arrives at runtime (Section~\ref{sec:guards}).  
For our SpGEMM example, it generates two candidates, one for dense workspaces and one for sparse.

\paragraph{Runtime} At run time, each guard reads the data of its operands and selects a candidate before the kernel starts.
To keep this decision cheap, the guard works in tiers.
Each tier gives a finer estimate at a higher cost, and the guard exits at the first tier that settles the decision.

For the SpGEMM of Fig.~\ref{fig:overview}, tier~0 reads only the operands' sizes and takes the sparse workspace if the product is too small to be worth analyzing.
Tier~1 makes one pass over the operands to bound the counts that decide the choice, the output's nonzeros and their disorder, and decides if every value within the bounds favors the same workspace.
If tier~1 cannot decide, tier~2 performs a sampled symbolic computation of the output and always returns a decision.

\section{Cost Model}
\label{sec:model}
This section defines the modeled cost for candidate templates of products and sums, detailing the cost model's building blocks, and cost equations in Sections ~\ref{sec:primitives-counts}, and~\ref{sec:cost-equations}, respectively. For element-wise multiplication, we found that merge is always fastest, so the runtime decision is vacuous. Full derivations are in the supplementary material. 
\begin{table}[t]
  \caption{The primitives, grouped by the kernels that use them. Each constant is a per-event cost, measured on the target machine.}
  \label{tab:primitives}
  \small
  \setlength{\tabcolsep}{4pt}
  \begin{tabularx}{\linewidth}{@{}l>{\raggedright\arraybackslash}X@{}}
    \toprule
    Primitive & Event \\
    \midrule
    \multicolumn{2}{@{}l}{\textbf{Workspaces}} \\
    $c_{\text{row}}$ & start an output row \\
    $c_{\text{flop}}^{s}$, $c_{\text{flop}}^{d}$ & one multiply--add into the sparse / dense workspace \\
    $c_{\text{scan}}$ & read one dense workspace cell \\
    $D_T$ & emit one nonzero from the dense workspace \\
    $G_T$ & first touch of a column (mark, append) \\
    $S_T$ & per-entry overhead of sorting the touched list \\
    $c_{\text{inv}}$ & one insertion-sort shift (one inversion) \\
    $c_{\text{run}}$ & start of a run of occupied cells in the dense scan \\
    \addlinespace[2pt]
    \multicolumn{2}{@{}l}{\textbf{Merge}} \\
    $c_{\text{kcmp}}$ & compare the current column of one input \\
    $c_{\text{kadv}}$ & advance one input past an emitted entry \\
    $c_{\text{flip}}$ & an input switching between holding and not holding the current column (one mispredicted branch) \\
    \addlinespace[2pt]
    \multicolumn{2}{@{}l}{\textbf{Materialisation}} \\
    $c_{\text{mat}}$ & write and re-read one intermediate entry \\
    \bottomrule
  \end{tabularx}
\end{table}

\subsection{Primitives and Counts}
\label{sec:primitives-counts}
\begin{table}[t]
  \caption{Counts the guards price. E: exact; B: bounded by tier 1; S: sampled by tier 2; M: available from metadata.}
  \label{tab:counts}
  \footnotesize
  \setlength{\tabcolsep}{3pt}
  \begin{tabular}{@{}llc@{}}
    \toprule
    Count & Meaning & How \\
    \midrule
    \multicolumn{3}{@{}l}{\emph{Product}} \\
    $F$ & multiply--adds & E \\
    $T$ & $\mathrm{nnz}(C)$ & B, S \\
    $I$ & touched-list inversions & B, S \\ 
    \midrule
    \multicolumn{3}{@{}l}{\emph{Chain}} \\
    $p_i$ & paths through row $i$ & E \\
    $F_s$, $T_s$ & stage $s$ multiply--adds, nnz & S \\
    $I^{(h)}$ & final-list inversions & S \\
    \midrule
    \multicolumn{3}{@{}l}{\emph{Sum}} \\
    $S$ & input entries & E \\
    $U$, $I$ & $\mathrm{nnz}(C)$, touched-list inversions & B, S \\
    $\mathit{Runs}$ & runs of consecutive columns & B, S \\
    $\mathit{Flip}$, $\mathit{Lscan}$ & operand switches, live-cursor scan & B, S \\
    $m$ & number of operands & M \\
    \midrule 
    \bottomrule
  \end{tabular}
\end{table}
COAST model is built from basic hardware-level building blocks called \textit{primitives} and \textit{counts}, which is the number of times a kernel performs a primitive on given operands. 
We define a primitive as a measure of 
the cost of a basic unit of computation used in a kernel measured on install with a microbenchmark discussed in Section ~\ref{sec:microbenchmark}. 
Count values are retrieved at runtime using the sparse input data. While some have a constant-time cost, such as the number of operands, others are expensive, like the number of multiply-adds, $F$.

Then, based on primitives and counts, the cost of a kernel is modeled as 
\begin{equation}
    \text{cost}=\sum_{p \in \text{primitives}} c_p \cdot n_p
    \label{eq:cost-overview}
\end{equation}
where $c_p$ is the measured cost of primitive $p$ and $n_p$ is its count on the given operands. 
Tables~\ref{tab:primitives} and~\ref{tab:counts} demonstrate the primitives and counts used by COAST, respectively.
Note that a model that only considers counts for operations may appear to ignore optimizing cache usage and branch prediction; however, counts alongside the primitives account for them as well.
For matrix products and matrix sums, we have different definitions of this linear cost model that we cover in sections~\ref{sec:product-derivation} and~\ref{sec:sums-cost}.

\subsection{Cost Equations}
\label{sec:cost-equations}
Each matrix operation has its own respective costs for sparse, dense, and (where available) direct merge workspaces, which we cover the cost-models for in this section.
\subsubsection{Matrix-Matrix Products}
\label{sec:product-derivation}
Consider $C_{ik}=A_{ij}B_{jk}$ where $A$ is $R \times K$ and $B$ is $K \times N$. 
We decide between dense and sparse workspaces.  
For output row $i$, let $f_i$ be the number of multiply-adds; let $t_i$ be the number of distinct columns of row $i$ of $C$; and let $inv_i$ be the number of inversions that the touched list of row $i$ of $C$ would do with a sparse workspace.
Then, following the structure of the costs being primitives multiplied by counts, the cost equations for dense and sparse workspaces are
\begin{equation}
    \text{dense}  = \textstyle\sum_i \bigl[\, c_{\text{row}}
     + c^{d}_{\text{flop}} f_i + c_{\text{scan}} N + D_T\, t_i \,\bigr].
     \label{eq:dense-cost}
\end{equation}
\begin{equation}
    \text{sparse} = \textstyle\sum_i \bigl[\, c_{\text{row}}
     + c^{s}_{\text{flop}} f_i + (G_T + S_T)\, t_i + c_{\text{inv}}\, \mathit{inv}_i \,\bigr].
     \label{eq:sparse-cost}
\end{equation}
The touched list is a concatenation of sorted runs, one per selected row of $B$, so insertion sort costs $\Theta(t_i + \mathit{inv}_i)$: linear when the runs arrive nearly in order, and quadratic only when many runs interleave.
Full derivations are available in the supplementary material. 
Let $F = \sum_i f_i$, $T = \sum_i t_i$, and $I = \sum_i inv_i$, then 
\begin{align}
    \Delta = \underbrace{c_{\text{scan}} R N}_{\text{dense scans every cell}}
&- \underbrace{\Big[(G_T + S_T - D_T)T + c_{\text{inv}}I\Big]}_{\text{sparse tracks and sorts its columns}} \\
&+ \underbrace{(c^{d}_{\text{flop}} - c^{s}_{\text{flop}})F}_{\text{multiply–add cost difference}}.
\label{eq:spgemm-rule}
\end{align}
and COAST picks the dense workspace when $\Delta < 0$. 

\subsubsection{Matrix Sums}
\label{sec:sums-cost}
Consider a sum $C_{ij}=A_{ij}+B_{ij}$ of sorted matrices. 
As sums can write in to output in sorted order, sums must choose between merge, sparse and dense workspaces. 
For a row $i$, let $a_{i}$ be the number of nonzeros in row $i$ of $A$. 
Let $s_i=a_{i}+b_i$ be the total number of nonzeros in the rows of all the operands and let $u_i$ be the number of nonzeros in row $i$ of $C$. 
Let $runs_i$ be the number of runs of consecutive columns in the output, and $flip_i$ denote how often an input switches between pointing to and not pointing to the current column for direct merge. 
Then as above, the cost are the primitives times their counts. Hence,
\begin{equation}
    \mathrm{dense}=\textstyle\sum_i \bigl[\,c_{\mathrm{row}}+c_\mathrm{scan}N+c_\mathrm{flop}^ds_i+D_T u_i+c_{\mathrm{run}} runs_i \,\bigr].
    \label{eq:dense-add-cost}
\end{equation}
\begin{equation}
    \mathrm{sparse}=\textstyle\sum_i \bigl[\,c_{\mathrm{row}}+c_\mathrm{flop}^ss_i +G_Tu_i+c_{\mathrm{inv}}inv_i \,\bigr].
    \label{eq:sparse-add-cost}
\end{equation}
\begin{equation}
    \text{merge} = \textstyle\sum_i \bigl[\,c_\text{kcmp}\,(4\,u_i + 2) + c_\text{kadv}\, s_i + c_\text{flip}\, \mathit{flip}_i \,\bigr].
    \label{eq:merge-add-cost}
\end{equation}
The $\mathit{runs}_i$ and $\mathit{flip}_i$ terms price branch mispredictions: the dense scan mispredicts once per run of occupied columns, and the merge once per switch.
For a fused sum of m operands, the comparison terms grow with m (supplementary material).
COAST compares the candidates pairwise, as for products.

\subsection{Microbenchmarking}
\label{sec:microbenchmark}

The heuristic primitives we use represent the basic units of sparse computation.  These are dependent on 
microarchitectural features and capture machine-specific characteristics such as cache size, branch predictor accuracy, memory bandwidth, and computation throughput, among others, which are measured by a single microbenchmark at installation.

Each microbenchmark times an exact code fragment taken from the generated kernels, not an idealised version of it, so the constant includes whatever the compiler does to that fragment.   The microbenchmarks set out to estimate the cost of the primitives in Table~\ref{tab:primitives} using one benchmark for each.  Based on our perf results, the microbenchmark performance is driven by cache sizes and by the branch predictor accuracy. 
Each benchmark runs pinned to one core, in several separate launches with the first discarded. On our main machine the whole suite takes 9 minutes.

\section{Guards}
\label{sec:guards}
\begin{figure*}[t]
  \centering
  \begin{tikzpicture}[
      font=\footnotesize,
      tier/.style={draw, rounded corners=2pt, align=left, text width=4.1cm,
                   minimum height=1.25cm, inner sep=4pt},
      skip/.style={tier, dashed, draw=gray, text=gray},
      op/.style={align=right, text width=2.1cm, anchor=east},
      head/.style={align=center, text width=4.1cm},
      go/.style={-{Stealth[length=4pt]}, thick},
    ]
    \node[head] at (0,   0.95) {\textbf{Tier 0}\\{\scriptsize metadata only}};
    \node[head] at (4.9, 0.95) {\textbf{Tier 1}\\{\scriptsize one pass, bounds}};
    \node[head] at (9.8, 0.95) {\textbf{Tier 2}\\{\scriptsize sampled symbolic pass}};
    \draw[go, gray] (-2.05, 1.65) -- node[above, font=\scriptsize]
      {each tier costs more and is more precise; it runs only if the previous one cannot decide} (11.95, 1.65);

    \node[op] at (-2.35, 0) {\textbf{Product} $A \times B$\\{\scriptsize sparse or dense}};
    \node[tier] (p0) at (0,   0) {Fewer than $1024$ nonzeros across all of the operands: \textbf{sparse}.};
    \node[tier] (p1) at (4.9, 0) {Work counted exactly; output size and disorder bounded.};
    \node[tier] (p2) at (9.8, 0) {Symbolic pass on rows sampled in proportion to their work, estimating output size and disorder.};

    \node[op] at (-2.35, -1.45) {\textbf{sum of $m$ operands}\\{\scriptsize merge, sparse or dense}};
    \node[tier] (s0) at (0,   -1.45) {Merge on sufficiently short chains.};
    \node[tier] (s1) at (4.9, -1.45) {Counts bounded from each operand's nonzeros; drop any kernel beaten over the whole range.};
    \node[tier] (s2) at (9.8, -1.45) {Per-row counts estimated, assuming the operands place their nonzeros independently.};

    \node[op] at (-2.35, -2.9) {\textbf{Fused chain}\\{\scriptsize sparse or dense per stage}};
    \node[tier] (c0) at (0,   -2.9) {Fewer than $1024$ nonzeros across all operands: \textbf{all sparse}.};
    \node[skip] (c1) at (4.9, -2.9) {No bounds: every stage after the first depends on intermediate rows.};
    \node[tier] (c2) at (9.8, -2.9) {Symbolic pass on rows sampled $\propto$ path count; for chain length $m$, prices all $2^{m-1}$ combinations.};

    \foreach \r in {p, s} {
      \draw[go] (\r0) -- (\r1);
      \draw[go] (\r1) -- (\r2);
    }
    \draw[go, gray, dashed] (c0) -- (c1);
    \draw[go, gray, dashed] (c1) -- (c2);
  \end{tikzpicture}
  \caption{The guard for each operation, with its candidates under its name. A guard runs its tiers from left to right and stops at the first one that settles the choice.}
  \label{fig:guards}
\end{figure*}
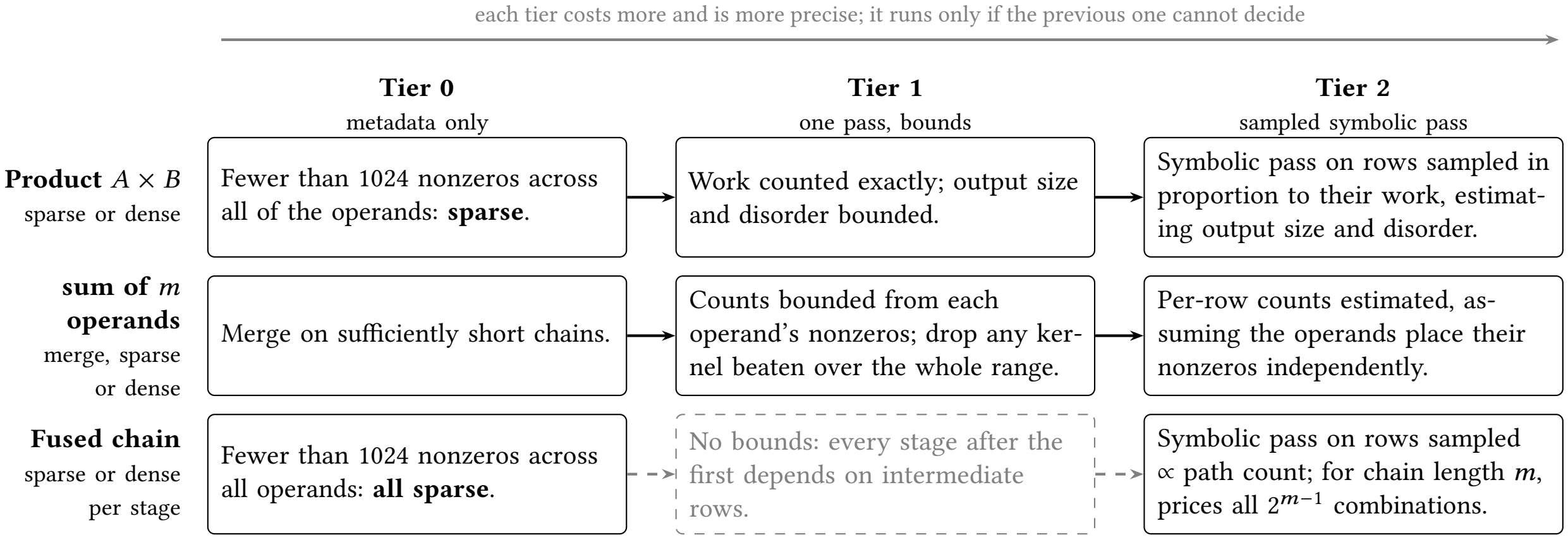

In this section, we'll discuss how COAST utilizes the cost model to make decisions at run time.
The guards are split into tiers that have trade increased granularity for increased overhead. 
Tier 0 uses fixed rules and meta data to make decisions in constant time. 
Tier 1 estimates the cost equations by placing bounds on the counts. 
Tier 2 estimates the cost equations directly by computing a symbolic execution 

\subsection{Products}
\label{sec:product-gate}
For a product $C_{ik}=A_{ij}B_{jk}$, the guard chooses between sparse and dense workspaces. Recall Eq.~\ref{eq:spgemm-rule}, the rule we derived was that we use a dense workspace if $\Delta < 0$. We want to use tiered gates to estimate $\Delta$. 

\subsubsection{Tier 0.}
A product whose operands have fewer than 1024 nonzeros in total uses a sparse workspace as the subsequent tiers take up too large a proportion of the total compute time to be useful. 

\subsubsection{Tier 1.} 
\label{sec:product-gate-1}
The guard reads the row lengths of $B$ from its row pointers and for each nonzero $A_{ij}$ adds the lengths $b_j$ of row $j$ of $B$ to a per-row total. This gives $f_i=\sum_j b_j$ for each row, and with it $F$ exactly. $T$ and $I$ cannot be obtained this way, as they depend n which columns the selected rows of $B$ share and in what order those columns arrive. Hence, we bound the per row instead:
\begin{itemize}
  \item $\max_j b_j \le t_i \le \min(f_i, N)$. Row $i$ of $C$ has at least as many distinct columns as the longest row of $B$ it selects, and no more than its number of multiply--adds or its width.
  \item $0 \le \mathit{inv}_i \le u_i(u_i - 1)/2$, where $u_i = \min(f_i, N)$, since a list of $u_i$ distinct columns has at most that many out-of-order pairs. If row $i$ of $A$ has a single nonzero, its touched list is one row of $B$, which is already sorted, so $\mathit{inv}_i = 0$.
\end{itemize}
Since $\Delta$ is linear in both $T$ and $I$, its smallest and largest values over these intervals are found at their endpoints. If the two values have the same sign, every $T$ and $I$ consistent with the bounds leads to the same choice, and the gate decides without looking further. A more rigorous treatment of the bounds is in the supplementary material. The pass reads only the nonzeros of $A$ and the row pointers of $B$. 
\subsubsection{Tier 2.} 
\label{sec:product-gate-2}
If the interval for $\Delta$ contains zero, the gate estimates $T$ and $I$ by running the symbolic multiplication on a sample of $A$'s rows. Once a symbolic execution is complete for a given row, COAST has the length its touched list $t_i$, and can count its inversions, $\mathit{inv}_i$, without sorting it, using a Fenwick tree over the column indices~\cite{fenwick1994}. The symbolic execution costs time proportional to $f_i$.

Rows with large $f_i$ contribute most to $T$ and $I$, and also cost the most to estimate, so the gate samples rows with probability proportional to $f_i$. It draws rows at random, with replacement, and runs until the symbolically executed multiply--adds reach a budget of 5\% of $F$. It then estimates
\begin{equation}
  \hat T = F \cdot \overline{t_i / f_i}, \qquad \hat I = F \cdot \overline{\mathit{inv}_i / f_i},
  \label{eq:product-sample}
\end{equation}
where the bar is the mean over the sampled rows, and evaluates $\Delta$ with $\hat T$ and $\hat I$. Both estimates are asymptotically unbiased (proof in supplementary material). 

\subsection{Enabling Fused Products}
\label{sec:fused-products}
Computed one product at a time, a chain \\ $Y_{(i_0, i_{m})} = A^{(0)}_{(i_0, i_1)} A^{(1)}_{(i_1, i_2)} \cdots A^{(m-1)}_{(i_{m-1}, i_{m})}$ of $m$ matrices builds each intermediate matrix, only for the next product to read it again. 
COAST enables fusion over this expression by delaying the reconstruction of a matrix until the final product has been calculated. 
COAST does this by computing the chain one row at a time, where row $i$ of $A^{(0)}A^{(1)}$ is built in a workspace before that row is fed directly to the next product. 
Intermediate sparse stages hand their rows on unsorted; only the final stage sorts.
COAST makes one workspace decision for each stage, shared by every row.  It does this because stages differ in density and structure between iterations.

\subsubsection{Tier 0}  
If the whole chain has fewer than $1024$ nonzeros, every stage uses a sparse workspace, since sampling would take too large a share of so small a kernel.

\subsubsection{Tier 1}  
Unlike a pairwise product, nothing past the first stage can be bounded from one pass over the inputs because a stage's counts depend on the rows the previous stage produces. The chain gate therefore goes straight to sampling and tier 2.

\subsubsection{Tier 2}
Like the other tier-2 guards, the chain guard estimates the counts in Eqs~\ref{eq:dense-cost}--\ref{eq:sparse-cost} by running the symbolic multiplication on a sample of rows. A chain adds two difficulties. First, the cost of a row of $A_0$ is not known in advance as a row with little work in the first stage can drive most of the work in the last. Second, the final stage's sort cost depends on the workspaces chosen at earlier stages.

To choose samples, the guard weights each row of $A_0$ by its \emph{path count}: the number of multiply--adds the row would cost through the whole chain if no partial sums were merged.
The guard samples rows in proportion to their path count until the sample covers 5\% of the total, so the rows that drive the chain's cost are the ones it examines, and scales each row's counts by the inverse of its probability.
Each sampled row is run through the chain once, which gives every stage's multiply--adds and distinct columns, as these do not depend on the workspaces chosen.
The final stage's sort depends only on which stage was the last dense one, so the guard measures one inversion count per possible choice of that stage and prices all combinations from these totals.

\subsection{Sums}
In sums, we consider programs of the form
$C_{ij}=A_{ij}+B_{ij}$  of size ($R \times N$)
We have two cases to consider, the single addition case which is always easy and chains of additions which result in large fused sums.
Fused sums do not require intermediates, so only a single
workspace is required.

\subsubsection{Tier 0}
We find that for sufficiently low $m$, merge was the fastest approach. As a result, as part of our microbenchmark, we find a threshold for which merge is the fastest approach: where it loses  by $<5\%$, the cost of running tier 1 on that input.   

\subsubsection{Tier 1}
Tier 1 finds $R$, $N$, and the number of nonzeroes  in each operands (which is the last entry of its row pointers). From this information, it bounds all the counts required by the cost equations (Eqs. \ref{eq:dense-add-cost}, ~\ref{eq:sparse-add-cost}, and ~\ref{eq:merge-add-cost}). The derivations for all of these are in the supplementary material, but for an example let's estimate $U=\sum_i u_i$, the total number of nonzeroes in $C$. Row $i$ of $C$ has at least as many nonzeroes as the longest row of an input matrix, and at most as many nonzeroes as $s_i$ or $N$. Hence, $\max_t a_{t,i} \le u_i \le \min(s_i, N)$. Summing over the rows we get 
\[
\max_t \text{nnz}(A_t) \le U \le \min\left( \sum_t \text{nnz}(A_t), RN\right)
\]
Once the bounds have been estimated in this way, COAST drops any kernel whose lowest possible cost is above another's highest. If only one remains it chooses that kernel.  

\subsubsection{Tier 2}
Tier 2 estimates each of the counts, instead of using bounds. To do this, it makes a simplifying assumption, which proves very effective: assuming that each input places its nonzeros uniformly and independently. From this assumption it estimates all the counts. A rigorous treatment of this, as well as all the formulas is given in the supplementary material. For an example, let's predict the number of nonzeros in a row $\hat u_i$. A column is empty in row $i$ of $C$ if and only if it is empty in every input row, so 
\[
\hat u_i=N \left(1- \prod_{t=1}^k (1-a_{t,i}/N) \right)
\]
where $1-a_{t,i}/N$ is the probability a row is empty, the product gives us the probability all rows are empty by independence, and if we multiply that by the number of rows $N$, we get the result. Galley derives something very similar for their analysis~\cite{galley}. Similar bounds are derived for other atoms from which the cost is estimated. The cheapest kernel is returned.

\begin{figure*}[h]
    \centering
    \includegraphics[width=\textwidth]{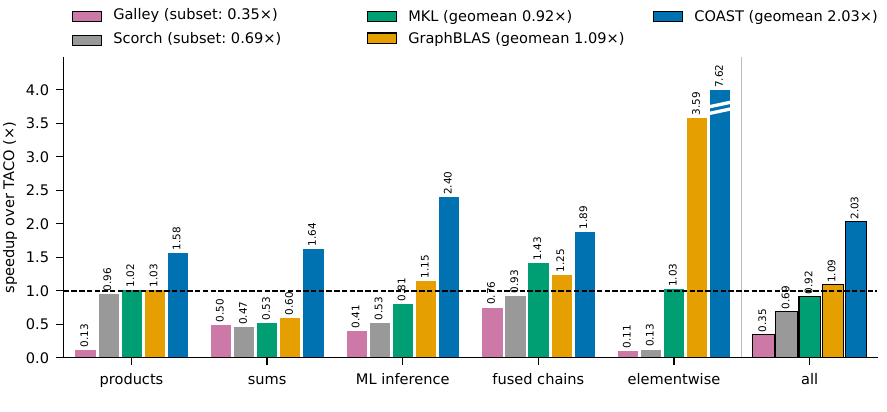}
    \caption{Speedup of COAST over each library and compiler.  Overall, COAST improves over the TACO baseline by a factor of 2x, with bigger improvements over Galley, Scorch and MKL\@.  Uses a broken axis for element-wise}
    \label{fig:speedup}
\end{figure*}   

\section{Evaluation}
\label{sec:eval}
We evaluate COAST on single operations and sparse inference workloads where the input can change from call to call. We show that deciding at run time from measured primitives yields kernels that are faster than those produced by other sparse libraries and compilers. We first discuss the experimental setup. Then, we split the evaluation into three sections: overall performance of COAST against other tools, the quality of decisions that the heuristic model makes, and an analysis of how well the model generalizes to other machines via microbenchmarking. 

\begin{table}[t]
  \caption{The kernels we evaluate. \emph{Num} different inputs to each program.  Kernels are taken from graph workloads, sparse neural networks and statistical analyses.}
  \label{tab:eval-kernels}
  \small
  \begin{tabular}{ll>{\raggedright\arraybackslash}crrr@{}}
\toprule
Operation & Num & Size & Nonzeros \\
\midrule
 $C_{ij} = A_{ik} A_{kj}$ &  71 & 2.0K--1.0M & 12K--5.1M \\
 $C_{ij} = A_{ik} A_{jk}$ &  14 & 16K--206K & 91K--3.5M \\
 $C_{ij} = A_{ik} B_{kj}$ &  17 & 12K--1.0M & 49K--4.2M \\
\midrule
 $C_{ij} = A^{(1)}_{ij} + \dots + A^{(k)}_{ij}$ &  40 & 16K & 65K--6.3M \\
\midrule
 $C_{ij} = A_{ik} B_{kj}$ &  46 & 4.1K--16K & 156K--2.6M \\
 $C_{ij} = A_{ik} B_{kj}$ &  8 & 3.0K--70K & 6.0K--689K \\
 $E_{im} = A_{ij} B_{jk} C_{kl} D_{lm}$ &  4 & 6.1K--14K & 39K--211K \\
 $C_{ij} = A^{(1)}_{ij} + \dots + A^{(k)}_{ij}$ &  1 & 16K & 33K \\
 \multirow{2}{*}{$\begin{aligned}
  Y^{(l)}_{ij} = \mathrm{R}&\mathrm{eLU}(Y^{(l-1)}_{ik} \\
                              &W^{(l)}_{kj} + b_j)
\end{aligned}$}
& 8 & 4.1K--60K & 886K--10M \\[20pt]
\midrule
 $D_{il} = A_{ij} B_{jk} C_{kl}$ &  36 & 16K--1.1M & 98K--6.2M \\
 $E_{im} = A_{ij} B_{jk} C_{kl} D_{lm}$ &  9 & 16K & 453K--2.6M \\
\midrule
 $C_{ij} = A_{ij} (A_{ik} A_{kj})$ &  8 & 16K & 95K--2.1M \\
 $C_{ij} = M_{ij} (A_{ik} B_{kj})$ &  9 & 16K & 189K--3.8M \\
 $D_{il} = A_{il} (A_{ij} B_{jk} C_{kl})$ &  9 & 16K & 508K--2.6M \\
\bottomrule
\end{tabular}
\end{table}

\subsection{Experimental Setup}
We evaluate on two machines. The main machine runs the entire suite of benchmarks; the secondary machine runs a subset of them designed to demonstrate how microbenchmarks allow the heuristic model to generalize across machines. 
\begin{itemize}
    \item \textbf{Main Machine.} Intel Core i7-8700K CPU \@ 3.70 GHz with 32 KB L1 data cache and 256KB L2 cache per core; 12 MB L3 cache. Turbo boost off.   
    \item \textbf{Secondary Machine.} Intel Core 5 210H CPU \@ 4.80GHz, 48 KB L1 data cache per core and 1.25 MB L2 shared with SMT sibling; 12 MB L3 cache. Turbo boost off; governor set to performance. 12 GB memory limit set with no swap. 
\end{itemize}
We pin all our benchmarks to a single performance core. 
We compile to \texttt{C} and all \texttt{C} is compiled with \texttt{gcc} 13.3.0 with \texttt{-O3}. 
Each measurement is the median of 5 runs, after one discarded launch to warm up the cache. COAST's reported time always includes the time of its guards.
Each tool we compare to is benchmarked with the same methodology.

Table~\ref{tab:eval-kernels} lists every kernel we evaluate and lists the real-world sparse tensors that we evaluate on. We evaluate on single operations and compound expressions across a wide range of different algorithms, from sparse neural networks to graph analytics.
We evaluate on a wide range of real-world sparse datasets from the SuiteSparse~\cite{suitesparse}, HPEC sparse DNN challenge~\cite{sparse_dnn_challenge}, and SNAP~\cite{snapnets}.
The datasets are paired with the problems the testing kernels represent; for example, we use the HPEC data for our full DNN pass.

We compare against two sparse libraries: \texttt{Graph-BLAS}~\cite{graphblas-api}, \texttt{MKL}~\cite{intel_mkl}  and the sparse tensor compilers \texttt{TACO}~\cite{taco:DenseWS}, \texttt{Galley}~\cite{galley} and \texttt{Scorch}~\cite{scorch}.
To ensure fairness, we use all libraries and compilers with their default schedule and wait until the sparse, sorted output that COAST produces is written before stopping our timing, using the evaluation framework each tool has.

\subsection{Overall Performance}

Figure~\ref{fig:speedup} shows the speedup of COAST and each library over TACO's default schedule. COAST is the fastest system in every category and is $2.03\times$ faster than the TACO baseline overall, with speedups of $2.9\times$ over Scorch, $2.2\times$ over MKL, and 1.9$\times$ over GraphBLAS, the strongest baseline. TACO and Scorch use a fixed method, or a fixed rule for choosing one, on every input.  TACO's default always builds each output row in a sparse workspace and sorts it at the end of the computation. In addition, over chains of inputs, the libraries like MKL cannot fuse operations, and so must use intermediaries between each operand, also contributing to COAST's speedup. 
We see a particularly large improvement of $7.6\times$ in the element-wise benchmark. This is driven by the fusion we enable that other techniques are not able to take advantage of.

\begin{figure}
    \centering
    \includegraphics[width=\columnwidth]{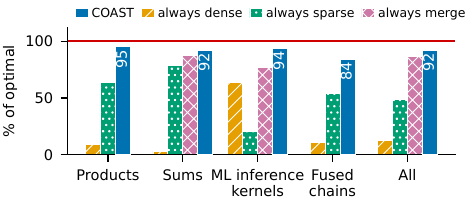}
    \caption{The \% of optimal runtime for each group (geometric mean over instances; 100\% is an oracle that always picks the fastest candidate).  COAST achieves an average of 92\% of the oracle's performance. COAST's timing includes the guard's time.}
    \label{fig:heuristic-optimal}
\end{figure}

Figure~\ref{fig:heuristic-optimal} further demonstrates this point by calculating the time that the kernel COAST produces (including the guard) as a percentage of the fastest kernel it could have produced. 
COAST's programs are on average $92\%$ optimal. 
Most importantly, COAST is ahead of both fixed choices in every group. 
The best geomean for the always dense and sparse approaches is $63.7\%$ and $63.4\%$, respectively.

\subsection{Heuristic Model Performance}

\begin{figure}[t]
  \centering
  \begin{subfigure}{\columnwidth}
    \centering
    \includegraphics[width=\linewidth]{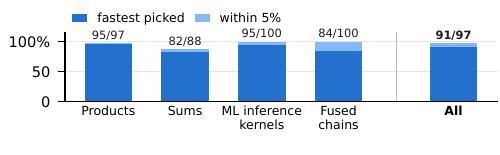}
    \caption{Main machine.}
    \label{fig:eval-accuracy-main}
  \end{subfigure}\\[0.5em]
  \begin{subfigure}{\columnwidth}
    \centering
    \includegraphics[width=\linewidth]{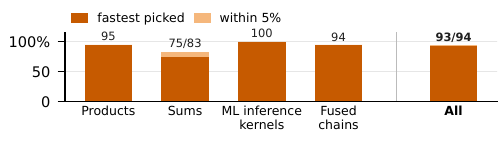}
    \caption{Second machine.}
    \label{fig:eval-accuracy-machine2}
  \end{subfigure}
  \caption{The accuracy of the heuristic model across different kernels on both our machines. The light bars represent when the model chooses wrong, but the chosen kernel is within 5\% of the fastest. Each machine chooses with its own primitives derived from the microbenchmarks.}
  \label{fig:eval-accuracy}
\end{figure}

\begin{figure}
    \centering
    \includegraphics[width=\columnwidth]{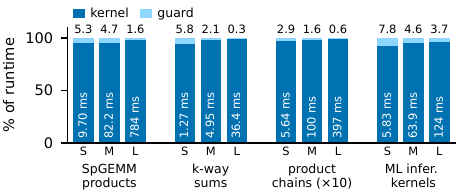}
    \caption{Share of COAST's runtime spent on the guard for small, medium and large inputs. Each bar is COAST's total time, with the light blue color and the number above the bar giving the proportion of the runtime spent on the guard.  The geomean overhead is 2.5\%.}
    \label{fig:guard-overhead}
\end{figure}

This section explores the accuracy and overhead of our heuristic model.

\subsubsection{Model Accuracy}
Figure~\ref{fig:eval-accuracy-main} shows the accuracy of the workspace decisions COAST makes across different programs, and how often the wrong choice costs $<5\%$. 
COAST picks correctly $91.1\%$ of the time. 
Further, many of COAST's mistakes are near-misses: including wrong choices that perform within 5\% of the oracle brings the accuracy up to $96.7\%$.
Figure~\ref{fig:eval-accuracy-machine2} shows the accuracy on the second machine.  On this machine, we achieve an accuracy of $93\%$, increasing to $94\%$ if we consider the near-misses.

\subsubsection{Model Overhead}
Figure~\ref{fig:guard-overhead} shows the proportion of COAST's runtime spent on the guard for small, medium, and large inputs. 
Across all our benchmarks, guards have a geometric mean overhead of $2.5\%$.

We also demonstrate that the guards scale with the size of the operands. 
As the operands grow in size, the proportion of the total work taken up by the guards shrinks proportionally.
This is an advantage of our guards; the work that the kernels do (e.g., matrix multiplication) grows super-linearly in the size of the input; however, the guards only grow linearly. 

\begin{figure}
    \centering
    \includegraphics[width=\linewidth]{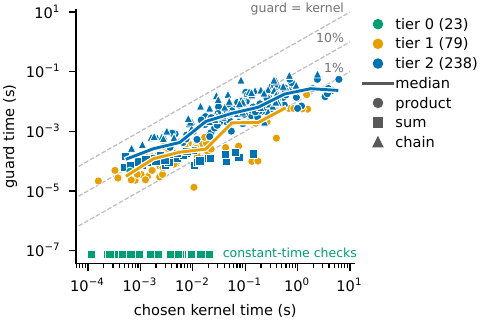}
    \caption{Guard time against the time of the kernel it chose, one point per product, sum or fused-chain decision. Dashed lines mark a guard costing 100\%, 10\% and 1\% of its kernel.  Solid lines give the median guard time of tiers~1 and~2 across kernel times; tier~1 stays below tier~2, and both rise more slowly than the dashed lines, so the guard's share of the kernel falls as kernels grow. The tier-0 decisions along the bottom are constant-time checks that take a fixed ${\sim}70$\,ns whatever the kernel's size. }
    \label{fig:tier-decisions}
\end{figure}

Figure~\ref{fig:tier-decisions} plots the time COAST's chosen kernel takes to run (without the guard) against the time the guard takes to run. 
As expected, the constant-time tier 0 checks are indeed constant time, and tier 1 checks take less time on average than tier 2.
Over all our benchmarks, 6.8\% settle at tier 0, 23.2\% settle at tier 1, and 70\% settle at tier 2. 
Tier 0 and 1 make $30\%$ of decisions at a fraction of tier 2's cost, demonstrating their importance.

\subsection{Performance Across Machines}
\begin{table}[t]
    \centering
    \setlength{\tabcolsep}{4pt}
    \begin{tabular}{@{}lrrr@{}}
    \toprule
    Primitive (ns) & machine 1 & machine 2 & ratio \\
    \midrule
    $c_{\text{flop}}^{s}$ (L2/DRAM) & 0.78/4.40 & 0.68/3.51 & 0.88/0.80 \\
    $c_{\text{flop}}^{d}$ (L2/DRAM) & 0.80/4.07 & 0.77/3.63 & 0.96/0.89 \\
    $c_{\text{scan}}$ & 0.66 & 0.25 & 0.37 \\
    $D_T$ (L2) & 1.91 & 3.85 & 2.00 \\
    $G_T$ (L2) & 1.33 & 1.41 & 1.05 \\
    $S_T$ & 0.84 & 0.59 & 0.71 \\
    $c_{\text{inv}}$ & 0.73 & 0.37 & 0.51 \\
    $c_{\text{kadv}}$ & 0.25 & 0.04 & 0.15 \\
    $c_{\text{flip}}$ & 2.64 & 2.03 & 0.77 \\
    $c_{\text{row}}$ & 0.50 & 0.50 & 1.00 \\
    $c_{\text{mat}}$ (L2) & 0.12 & 0.12 & 1.00 \\
    \midrule
    $c_{\text{scan}} / c_{\text{inv}}$ & 0.91 & 0.67 & 0.73 \\
    $c_{\text{scan}} / G_T$ (L2) & 0.50 & 0.18 & 0.35 \\
    $D_T / G_T$ (L2) & 1.43 & 2.73 & 1.92 \\
    $c^d_{\text{flop}} / c^s_{\text{flop}}$ (L2) & 1.02 & 1.12 & 1.10 \\
    \bottomrule
    \end{tabular}
    \caption{Measured primitives on both our machines and the ratios between them (machine 2 over machine 1). The ratios that are important for deciding between approaches are listed in the second half.}
    \label{tab:two-machine-primitives}
\end{table}
We first show that the primitives change substantially between machines, and in different directions. Table~\ref{tab:two-machine-primitives} lists the primitives measured on both machines. Reading a dense workspace cell, $c_\text{scan}$, costs 2.7$\times$ less on the second machine, while emitting a nonzero from a dense workspace, $D_T$, costs twice as much. The ratio that matters most, $c_\text{scan}/c_\text{inv}$, falls by 27\%, so on the second machine dense workspaces are relatively cheaper and the model moves the crossover towards the dense workspace.

Despite this, Figure~\ref{fig:eval-accuracy-machine2} demonstrates that the decision accuracy is comparable on the second machine. Undergoing its own microbenchmarking procedure, the second machine demonstrates 93\% decision accuracy, 94\% if we include kernels that are within 5\% of the fastest. Recall Figure~\ref{fig:eval-accuracy-main} had 91\% and 97\% accuracy for those two numbers, respectively.

\section{Related Work}
\subsection{Sparse Tensor Compilers}
\label{sec:related_compiler}
Sparse linear algebra has gained significant research attention, resulting in compilers designed to automate and optimize its computation.
The TACO compiler can support dense workspaces~\cite{taco,taco:DenseWS,taco:MLIR}, which users provide through its scheduling language at compile time. 
A compile-time auto-scheduler~\cite{taco:autoscheduler} was designed for TACO, which is limited to dense workspaces due to TACO's support.
WACO proposed a neural-based method for co-optimizing the format and scheduling, given the sparsity pattern of the input sparse tensor targeting TACO~\cite{waco}; however, it is limited to either dense output or sparse output that follows the same sparsity pattern as one of the inputs.
Support for sparse workspaces was added to the TACO compiler~\cite{taco:SparseWS}, and Finch~\cite{finch} stores sparse data in various formats that potentially can support different workspaces.
However, they both rely on the user to provide the workspace strategy at compile time, whereas this paper focuses on selecting the best strategy given sparse inputs.
Scorch~\cite{scorch} proposed a fast cost-model-based autoscheduler for sparse machine learning frameworks, and Galley~\cite{galley} is a cost-based query optimizer that utilizes the Finch~\cite{finch} compiler for compilation and execution; both compilers decide between dense and sparse workspaces.
We performed extensive evaluations and showed that COAST outperforms both Scorch and Galley compilers.
Other sophisticated compilers optimize sparse linear algebra; however, they offer limited support for output sparsity and no support for scattering values into sparse output~\cite{sparsePoly, sparseTIR}.

SparseLNR~\cite{sparselnr} extends TACO's scheduling language to support distribution and loop fusion to improve locality of complex tensor algebra computation, and TIRAMISU~\cite{tiramisu} proposes a polyhedral compiler for sparse and dense deep learning by sparsifying neural network weights and enabling optimization through a scheduling language similar to TACO.
CoNST~\cite{const} focuses on iteration order, loop fusion, and the number of intermediate tensors. 
However, none of these consider sparse output, which is the focus of this paper.
FaSTCC~\cite{fastcc} addresses loop permutation and tiling. It also utilizes probabilistic modeling based on tensor-wide sparsity to select between dense and sparse workspaces. COAST estimates row-wide sparsity using machine-dependent primitives and ordered output.

\subsection{Sparse Tensor Libraries}
\label{sec:related_libraries}
Sparse linear algebra libraries handle sparse output through hand-tuned kernels.
For SpGEMM, they are typically built on Gustavson's row-wise algorithm~\cite{gustavson}; examples include MKL~\cite{intel_mkl} and GraphBLAS~\cite{graphblas-paper, graphblas-api}.
High-level environments such as Eigen~\cite{eigen} use a built-in dense workspace kernel for SpGEMM.
In the evaluation section, we compared COAST to two representative libraries, MKL and GraphBLAS.

\section{Conclusion}
\label{sec:conclusion}

The fastest kernel for a sparse operation depends on the microarchitecture and the data, which may not be known until runtime and can change on every call.   In this paper we have developed COAST, a compiler tool that generates a series of \textit{tiered} guards that enable fast decision-making based off of machine-dependent heuristics.   We have introduced a benchmarking methodology for finding these heuristics on each machine, and show speedups of 2x over TACO and 2.2x over MKL on a wide range of sparse workloads.  We show 92\% of the performance of an oracle.   Our results demonstrate that it is possible to derive fast, portable heuristics for deciding which sparse workspace should be used.

\section{AI Use Declaration}
We used Claude to help build and install competing strategies, clean up the codebase and build the testing infrastructure.

\FloatBarrier

\bibliographystyle{ACM-Reference-Format}
\bibliography{refs}

@article{taco:SparseWS,
author = {Zhang, Genghan and Hsu, Olivia and Kjolstad, Fredrik},
title = {Compilation of Modular and General Sparse Workspaces},
year = {2024},
issue_date = {June 2024},
publisher = {Association for Computing Machinery},
address = {New York, NY, USA},
volume = {8},
number = {PLDI},
url = {https://doi.org/10.1145/3656426},
doi = {10.1145/3656426},
journal = {Proc. ACM Program. Lang.},
month = jun,
articleno = {196},
numpages = {26}
}

@inproceedings{taco:DenseWS,
author = {Kjolstad, Fredrik and Ahrens, Willow and Kamil, Shoaib and Amarasinghe, Saman},
title = {Tensor algebra compilation with workspaces},
year = {2019},
isbn = {9781728114361},
publisher = {IEEE Press},
booktitle = {Proceedings of the 2019 IEEE/ACM International Symposium on Code Generation and Optimization},
pages = {180–192},
numpages = {13},
location = {Washington, DC, USA},
series = {CGO 2019}
}

@article{taco,
author = {Kjolstad, Fredrik and Kamil, Shoaib and Chou, Stephen and Lugato, David and Amarasinghe, Saman},
title = {The tensor algebra compiler},
year = {2017},
issue_date = {October 2017},
publisher = {Association for Computing Machinery},
address = {New York, NY, USA},
volume = {1},
number = {OOPSLA},
url = {https://doi.org/10.1145/3133901},
doi = {10.1145/3133901},
journal = {Proc. ACM Program. Lang.},
month = oct,
articleno = {77},
numpages = {29}
}

@article{Finch,
author = {Ahrens, Willow and Collin, Teodoro Fields and Patel, Radha and Deeds, Kyle and Hong, Changwan and Amarasinghe, Saman},
title = {Finch: Sparse and Structured Tensor Programming with Control Flow},
year = {2025},
issue_date = {April 2025},
publisher = {Association for Computing Machinery},
address = {New York, NY, USA},
volume = {9},
number = {OOPSLA1},
url = {https://doi.org/10.1145/3720473},
doi = {10.1145/3720473},
journal = {Proc. ACM Program. Lang.},
month = apr,
articleno = {117},
numpages = {31}
}

@article{galley,
author = {Deeds, Kyle and Ahrens, Willow and Balazinska, Magdalena and Suciu, Dan},
title = {Galley: Modern Query Optimization for Sparse Tensor Programs},
year = {2025},
issue_date = {June 2025},
publisher = {Association for Computing Machinery},
address = {New York, NY, USA},
volume = {3},
number = {3},
url = {https://doi.org/10.1145/3725301},
doi = {10.1145/3725301},
journal = {Proc. ACM Manag. Data},
month = jun,
articleno = {164},
numpages = {24}
}

@inproceedings{taco:autoscheduler,
author = {Ahrens, Willow and Kjolstad, Fredrik and Amarasinghe, Saman},
title = {Autoscheduling for sparse tensor algebra with an asymptotic cost model},
year = {2022},
isbn = {9781450392655},
publisher = {Association for Computing Machinery},
address = {New York, NY, USA},
url = {https://doi.org/10.1145/3519939.3523442},
doi = {10.1145/3519939.3523442},
booktitle = {Proceedings of the 43rd ACM SIGPLAN International Conference on Programming Language Design and Implementation},
pages = {269–285},
numpages = {17},
location = {San Diego, CA, USA},
series = {PLDI 2022}
}

@INPROCEEDINGS{scorch,
  author={Yan, Bobby and Root, Alexander J and Gale, Trevor and Broman, David and Kjolstad, Fredrik},
  booktitle={2026 IEEE/ACM International Symposium on Code Generation and Optimization (CGO)}, 
  title={Fast Autoscheduling for Sparse ML Frameworks}, 
  year={2026},
  volume={},
  number={},
  pages={28-43},
  doi={10.1109/CGO68049.2026.11394842}}

@article{gustavson,
author = {Gustavson, Fred G.},
title = {Two Fast Algorithms for Sparse Matrices: Multiplication and Permuted Transposition},
year = {1978},
issue_date = {Sept. 1978},
publisher = {Association for Computing Machinery},
address = {New York, NY, USA},
volume = {4},
number = {3},
issn = {0098-3500},
url = {https://doi.org/10.1145/355791.355796},
doi = {10.1145/355791.355796},
journal = {ACM Trans. Math. Softw.},
month = sep,
pages = {250–269},
numpages = {20}
}

@article{sparsePoly,
author = {Zhao, Tuowen and Popoola, Tobi and Hall, Mary and Olschanowsky, Catherine and Strout, Michelle},
title = {Polyhedral Specification and Code Generation of Sparse Tensor Contraction with Co-iteration},
year = {2022},
issue_date = {March 2023},
publisher = {Association for Computing Machinery},
address = {New York, NY, USA},
volume = {20},
number = {1},
issn = {1544-3566},
url = {https://doi.org/10.1145/3566054},
doi = {10.1145/3566054},
journal = {ACM Trans. Archit. Code Optim.},
month = dec,
articleno = {16},
numpages = {26}
}

@inproceedings{sparseTIR,
author = {Ye, Zihao and Lai, Ruihang and Shao, Junru and Chen, Tianqi and Ceze, Luis},
title = {SparseTIR: Composable Abstractions for Sparse Compilation in Deep Learning},
year = {2023},
isbn = {9781450399180},
publisher = {Association for Computing Machinery},
address = {New York, NY, USA},
url = {https://doi.org/10.1145/3582016.3582047},
doi = {10.1145/3582016.3582047},
booktitle = {Proceedings of the 28th ACM International Conference on Architectural Support for Programming Languages and Operating Systems, Volume 3},
pages = {660–678},
numpages = {19},
location = {Vancouver, BC, Canada},
series = {ASPLOS 2023}
}

@inproceedings{waco,
author = {Won, Jaeyeon and Mendis, Charith and Emer, Joel S. and Amarasinghe, Saman},
title = {WACO: Learning Workload-Aware Co-optimization of the Format and Schedule of a Sparse Tensor Program},
year = {2023},
isbn = {9781450399166},
publisher = {Association for Computing Machinery},
address = {New York, NY, USA},
url = {https://doi.org/10.1145/3575693.3575742},
doi = {10.1145/3575693.3575742},
booktitle = {Proceedings of the 28th ACM International Conference on Architectural Support for Programming Languages and Operating Systems, Volume 2},
pages = {920–934},
numpages = {15},
location = {Vancouver, BC, Canada},
series = {ASPLOS 2023}
}

@article{taco:MLIR,
author = {Bik, Aart and Koanantakool, Penporn and Shpeisman, Tatiana and Vasilache, Nicolas and Zheng, Bixia and Kjolstad, Fredrik},
title = {Compiler Support for Sparse Tensor Computations in MLIR},
year = {2022},
issue_date = {December 2022},
publisher = {Association for Computing Machinery},
address = {New York, NY, USA},
volume = {19},
number = {4},
issn = {1544-3566},
url = {https://doi.org/10.1145/3544559},
doi = {10.1145/3544559},
journal = {ACM Trans. Archit. Code Optim.},
month = sep,
articleno = {50},
numpages = {25}
}

@inproceedings{sparselnr,
author = {Dias, Adhitha and Sundararajah, Kirshanthan and Saumya, Charitha and Kulkarni, Milind},
title = {SparseLNR: accelerating sparse tensor computations using loop nest restructuring},
year = {2022},
isbn = {9781450392815},
publisher = {Association for Computing Machinery},
address = {New York, NY, USA},
url = {https://doi.org/10.1145/3524059.3532386},
doi = {10.1145/3524059.3532386},
booktitle = {Proceedings of the 36th ACM International Conference on Supercomputing},
articleno = {15},
numpages = {14},
location = {Virtual Event},
series = {ICS '22}
}

@misc{tiramisu,
      title={TIRAMISU: A Polyhedral Compiler for Dense and Sparse Deep Learning}, 
      author={Riyadh Baghdadi and Abdelkader Nadir Debbagh and Kamel Abdous and Fatima Zohra Benhamida and Alex Renda and Jonathan Elliott Frankle and Michael Carbin and Saman Amarasinghe},
      year={2020},
      eprint={2005.04091},
      archivePrefix={arXiv},
      primaryClass={cs.DC},
      url={https://arxiv.org/abs/2005.04091}, 
}

@article{const,
author = {Raje, Saurabh and Xu, Yufan and Rountev, Atanas and Valeev, Edward F. and Sadayappan, P.},
title = {CoNST: Code Generator for Sparse Tensor Networks},
year = {2024},
issue_date = {December 2024},
publisher = {Association for Computing Machinery},
address = {New York, NY, USA},
volume = {21},
number = {4},
issn = {1544-3566},
url = {https://doi.org/10.1145/3689342},
doi = {10.1145/3689342},
journal = {ACM Trans. Archit. Code Optim.},
month = nov,
articleno = {82},
numpages = {24}
}

@manual{intel_mkl,
  title  = {{Intel oneAPI Math Kernel Library (oneMKL)}},
  author = {{Intel Corporation}},
  year   = {2024},
  note   = {Available: \url{https://www.intel.com/content/www/us/en/developer/tools/oneapi/onemkl.html}}
}

@inproceedings{graphblas-paper,
  title     = {Mathematical Foundations of the {GraphBLAS}},
  author    = {Kepner, Jeremy and Aaltonen, Peter and Bader, David and 
               Bulu{\c{c}}, Aydin and Franchetti, Franz and Gilbert, John 
               and Hutchison, Dylan and Kumar, Manoj and Lumsdaine, Andrew 
               and Meylan, Henning and others},
  booktitle = {2016 IEEE High Performance Extreme Computing Conference (HPEC)},
  pages     = {1--9},
  year      = {2016},
  organization = {IEEE}
}

@inproceedings{graphblas-api,
  title     = {Design of the {GraphBLAS} {API} for {C}},
  author    = {Bulu{\c{c}}, Aydin and Mattson, Timothy and McMillan, Scott 
               and Moreira, Jos{\'e} and Yang, Carl},
  booktitle = {2017 IEEE International Parallel and Distributed Processing 
               Symposium Workshops (IPDPSW)},
  pages     = {643--652},
  year      = {2017},
  organization = {IEEE}
}

@misc{eigen,
  author       = {Guennebaud, Ga\"{e}l and Jacob, Beno\^{i}t and others},
  title        = {Eigen},
  howpublished = {\url{http://eigen.tuxfamily.org}},
  volume       = {3},
  year         = {2010}
}

@article{workspace:matlab,
author = {Gilbert, John R. and Moler, Cleve and Schreiber, Robert},
title = {Sparse Matrices in MATLAB: Design and Implementation},
journal = {SIAM Journal on Matrix Analysis and Applications},
volume = {13},
number = {1},
pages = {333-356},
year = {1992},
doi = {10.1137/0613024},

URL = { 
    
        https://doi.org/10.1137/0613024
    
    

},
eprint = { 
    
        https://doi.org/10.1137/0613024
    
    

}
}

@inproceedings{speck,
author = {Parger, Mathias and Winter, Martin and Mlakar, Daniel and Steinberger, Markus},
title = {spECK: accelerating GPU sparse matrix-matrix multiplication through lightweight analysis},
year = {2020},
isbn = {9781450368186},
publisher = {Association for Computing Machinery},
address = {New York, NY, USA},
url = {https://doi.org/10.1145/3332466.3374521},
doi = {10.1145/3332466.3374521},
booktitle = {Proceedings of the 25th ACM SIGPLAN Symposium on Principles and Practice of Parallel Programming},
pages = {362–375},
numpages = {14},
location = {San Diego, California},
series = {PPoPP '20}
}

@inproceedings{workspace:hash-based,
author = {Anh, Pham Nguyen Quang and Fan, Rui and Wen, Yonggang},
title = {Balanced Hashing and Efficient GPU Sparse General Matrix-Matrix Multiplication},
year = {2016},
isbn = {9781450343619},
publisher = {Association for Computing Machinery},
address = {New York, NY, USA},
url = {https://doi.org/10.1145/2925426.2926273},
doi = {10.1145/2925426.2926273},
booktitle = {Proceedings of the 2016 International Conference on Supercomputing},
articleno = {36},
numpages = {12},
location = {Istanbul, Turkey},
series = {ICS '16}
}

@INPROCEEDINGS{workspace:hash-based-2,
  author={Nagasaka, Yusuke and Nukada, Akira and Matsuoka, Satoshi},
  booktitle={2017 46th International Conference on Parallel Processing (ICPP)}, 
  title={High-Performance and Memory-Saving Sparse General Matrix-Matrix Multiplication for NVIDIA Pascal GPU}, 
  year={2017},
  volume={},
  number={},
  pages={101-110},
  doi={10.1109/ICPP.2017.19}}

@INPROCEEDINGS{workspace:heap-based,
  author={Buluc, Aydin and Gilbert, John R.},
  booktitle={2008 IEEE International Symposium on Parallel and Distributed Processing}, 
  title={On the representation and multiplication of hypersparse matrices}, 
  year={2008},
  volume={},
  number={},
  pages={1-11},
  doi={10.1109/IPDPS.2008.4536313}}

@inproceedings{spdistal,
author = {Yadav, Rohan and Aiken, Alex and Kjolstad, Fredrik},
title = {SpDISTAL: compiling distributed sparse tensor computations},
year = {2022},
isbn = {9784665454445},
publisher = {IEEE Press},
booktitle = {Proceedings of the International Conference on High Performance Computing, Networking, Storage and Analysis},
articleno = {59},
numpages = {15},
location = {Dallas, Texas},
series = {SC '22}
}

@inproceedings{baco,
author = {Hellsten, Erik Orm and Souza, Artur and Lenfers, Johannes and Lacouture, Rubens and Hsu, Olivia and Ejjeh, Adel and Kjolstad, Fredrik and Steuwer, Michel and Olukotun, Kunle and Nardi, Luigi},
title = {BaCO: A Fast and Portable Bayesian Compiler Optimization Framework},
year = {2024},
isbn = {9798400703942},
publisher = {Association for Computing Machinery},
address = {New York, NY, USA},
url = {https://doi.org/10.1145/3623278.3624770},
doi = {10.1145/3623278.3624770},
booktitle = {Proceedings of the 28th ACM International Conference on Architectural Support for Programming Languages and Operating Systems, Volume 4},
pages = {19–42},
numpages = {24},
location = {Vancouver, BC, Canada},
series = {ASPLOS '23}
}

@inproceedings{autotuner2,
author = {Xie, Zhen and Tan, Guangming and Liu, Weifeng and Sun, Ninghui},
title = {IA-SpGEMM: an input-aware auto-tuning framework for parallel sparse matrix-matrix multiplication},
year = {2019},
isbn = {9781450360791},
publisher = {Association for Computing Machinery},
address = {New York, NY, USA},
url = {https://doi.org/10.1145/3330345.3330354},
doi = {10.1145/3330345.3330354},
booktitle = {Proceedings of the ACM International Conference on Supercomputing},
pages = {94–105},
numpages = {12},
location = {Phoenix, Arizona},
series = {ICS '19}
}

@inproceedings{fastcc,
author = {Raje, Saurabh and McCoy, Hunter and Rountev, Atanas and Pandey, Prashant and Sadayappan, P.},
title = {FaSTCC: Fast Sparse Tensor Contractions on CPUs},
year = {2025},
isbn = {9798400714665},
publisher = {Association for Computing Machinery},
address = {New York, NY, USA},
url = {https://doi.org/10.1145/3712285.3759841},
doi = {10.1145/3712285.3759841},
booktitle = {Proceedings of the International Conference for High Performance Computing, Networking, Storage and Analysis},
pages = {617–630},
numpages = {14},
location = {St. Louis, MO, USA},
series = {SC '25}
}

@article{suitesparse,
author = {Davis, Timothy A. and Hu, Yifan},
title = {The university of Florida sparse matrix collection},
year = {2011},
issue_date = {November 2011},
publisher = {Association for Computing Machinery},
address = {New York, NY, USA},
volume = {38},
number = {1},
issn = {0098-3500},
url = {https://doi.org/10.1145/2049662.2049663},
doi = {10.1145/2049662.2049663},
journal = {ACM Trans. Math. Softw.},
month = dec,
articleno = {1},
numpages = {25}
}

@INPROCEEDINGS{sparse_dnn_challenge,
  author={Kepner, Jeremy and Alford, Simon and Gadepally, Vijay and Jones, Michael and Milechin, Lauren and Robinett, Ryan and Samsi, Sid},
  booktitle={2019 IEEE High Performance Extreme Computing Conference (HPEC)}, 
  title={Sparse Deep Neural Network Graph Challenge}, 
  year={2019},
  volume={},
  number={},
  pages={1-7},
  doi={10.1109/HPEC.2019.8916336}}

@misc{snapnets,
  author       = {Jure Leskovec and Andrej Krevl},
  title        = {{SNAP Datasets}: {Stanford} Large Network Dataset Collection},
  howpublished = {\url{http://snap.stanford.edu/data}},
  month        = jun,
  year         = 2014
}

@manual{nvidia_cusparse,
  title        = {{cuSPARSE} Library Documentation},
  author       = {{NVIDIA Corporation}},
  year         = {2026},
  note         = {Version 13.5},
  url          = {https://docs.nvidia.com/cuda/cusparse/}
}

@incollection{torch,
  title     = {PyTorch: An Imperative Style, High-Performance Deep Learning Library},
  author    = {Paszke, Adam and Gross, Sam and Massa, Francisco and Lerer, Adam and Bradbury, James and Chanan, Gregory and Killeen, Trevor and Lin, Zeming and Gimelshein, Natalia and Antiga, Luca and Desmaison, Alban and Kopf, Andreas and Yang, Edward and DeVito, Zachary and Raison, Martin and Tejani, Alykhan and Chilamkurthy, Sasank and Steiner, Benoit and Fang, Lu and Bai, Junjie and Chintala, Soumith},
  booktitle = {Advances in Neural Information Processing Systems 32},
  pages     = {8024--8035},
  year      = {2019},
  publisher = {Curran Associates, Inc.},
  url       = {http://papers.neurips.cc/paper/9015-pytorch-an-imperative-style-high-performance-deep-learning-library.pdf}
}

@article{virtanen_scipy_2020,
  title = {{SciPy} 1.0: fundamental algorithms for scientific computing in {Python}},
  volume = {17},
  issn = {1548-7105},
  url = {https://doi.org/10.1038/s41592-019-0686-2},
  doi = {10.1038/s41592-019-0686-2},
  number = {3},
  journal = {Nature Methods},
  author = {Virtanen, Pauli and Gommers, Ralf and Oliphant, Travis E. and Haberland, Matt and Reddy, Tyler and Cournapeau, David and Burovski, Evgeni and Peterson, Pearu and Weckesser, Warren and Bright, Jonathan and van der Walt, Stéfan J. and Brett, Matthew and Wilson, Joshua and Millman, K. Jarrod and Mayorov, Nikolay and Nelson, Andrew R. J. and Jones, Eric and Kern, Robert and Larson, Eric and Carey, C. J. and Polat, İlhan and Feng, Yu and Moore, Eric W. and VanderPlas, Jake and Laxalde, Denis and Perktold, Josef and Cimrman, Robert and Henriksen, Ian and Quintero, E. A. and Harris, Charles R. and Archibald, Anne M. and Ribeiro, Antônio H. and Pedregosa, Fabian and van Mulbregt, Paul and Vijaykumar, Aditya and Bardelli, Alessandro Pietro and Rothberg, Alex and Hilboll, Andreas and Kloeckner, Andreas and Scopatz, Anthony and Lee, Antony and Rokem, Ariel and Woods, C. Nathan and Fulton, Chad and Masson, Charles and Häggström, Christian and Fitzgerald, Clark and Nicholson, David A. and Hagen, David R. and Pasechnik, Dmitrii V. and Olivetti, Emanuele and Martin, Eric and Wieser, Eric and Silva, Fabrice and Lenders, Felix and Wilhelm, Florian and Young, G. and Price, Gavin A. and Ingold, Gert-Ludwig and Allen, Gregory E. and Lee, Gregory R. and Audren, Hervé and Probst, Irvin and Dietrich, Jörg P. and Silterra, Jacob and Webber, James T. and Slavič, Janko and Nothman, Joel and Buchner, Johannes and Kulick, Johannes and Schönberger, Johannes L. and de Miranda Cardoso, José Vinícius and Reimer, Joscha and Harrington, Joseph and Rodríguez, Juan Luis Cano and Nunez-Iglesias, Juan and Kuczynski, Justin and Tritz, Kevin and Thoma, Martin and Newville, Matthew and Kümmerer, Matthias and Bolingbroke, Maximilian and Tartre, Michael and Pak, Mikhail and Smith, Nathaniel J. and Nowaczyk, Nikolai and Shebanov, Nikolay and Pavlyk, Oleksandr and Brodtkorb, Per A. and Lee, Perry and McGibbon, Robert T. and Feldbauer, Roman and Lewis, Sam and Tygier, Sam and Sievert, Scott and Vigna, Sebastiano and Peterson, Stefan and More, Surhud and Pudlik, Tadeusz and Oshima, Takuya and Pingel, Thomas J. and Robitaille, Thomas P. and Spura, Thomas and Jones, Thouis R. and Cera, Tim and Leslie, Tim and Zito, Tiziano and Krauss, Tom and Upadhyay, Utkarsh and Halchenko, Yaroslav O. and Vázquez-Baeza, Yoshiki and {SciPy 1.0 Contributors}},
  month = mar,
  year = {2020},
  pages = {261--272},
}

@inproceedings{tensroflow,
author = {Abadi, Mart{\'i}n and Barham, Paul and Chen, Jianmin and Chen, Zhifeng and Davis, Andy and Dean, Jeffrey and Devin, Matthieu and Ghemawat, Sanjay and Irving, Geoffrey and Isard, Michael and Kudlur, Manjunath and Levenberg, Josh and Monga, Rajat and Moore, Sherry and Murray, Derek G. and Steiner, Benoit and Tucker, Paul and Vasudevan, Vijay and Warden, Pete and Wicke, Martin and Yu, Yuan and Zheng, Xiaoqiang},
title = {TensorFlow: a system for large-scale machine learning},
year = {2016},
isbn = {9781931971331},
publisher = {USENIX Association},
address = {USA},
booktitle = {Proceedings of the 12th USENIX Conference on Operating Systems Design and Implementation},
pages = {265–283},
numpages = {19},
location = {Savannah, GA, USA},
series = {OSDI'16}
}

@article{fenwick1994,
  author  = {Peter M. Fenwick},
  title   = {A New Data Structure for Cumulative Frequency Tables},
  journal = {Software: Practice and Experience},
  volume  = {24}, number = {3}, pages = {327--336}, year = {1994}
}

\clearpage

\appendix
\section*{Appendix}

Section, equation, table and figure numbers prefixed with ``P'' refer to the paper (e.g.\ Eq.~P9 is Eq.~(9) of the paper).

\section{Cost Model Equations}
\label{app-sec:model}

This section gives the full derivations of the cost equations of Section~P4.2.
The primitives and counts are those of Tables~P1 and~P2; each primitive is measured once per machine (Section~P4.3), and each count is the number of times a kernel performs that primitive on the given operands.
A kernel's cost is $\sum_p c_p n_p$ (Eq.~P1).

\paragraph{Element-wise products.}
An element-wise product can write its output in order, so it is computed by a direct merge of its operands.
We found merge to be fastest in every case we measured, so the run-time decision is vacuous and COAST emits no guard for it.

\subsection{Matrix-Matrix Products}
\label{app-sec:product-derivation}

Consider $C_{ik}=A_{ij}B_{jk}$ where $A$ is $R \times K$ and $B$ is $K \times N$, and COAST decides between a dense and a sparse workspace.
For output row $i$, let $f_i$ be the number of multiply--adds, $t_i$ the number of distinct columns of row $i$ of $C$, and $\mathit{inv}_i$ the number of inversions in the touched list of row $i$ of $C$ with a sparse workspace.

\paragraph{Dense workspace.}
For each row, the kernel initialises the output row ($c_{\text{row}}$), performs $f_i$ multiply--adds into the dense array ($c^{d}_{\text{flop}}$ each), scans all $N$ cells to find the nonzeros ($c_{\text{scan}}$ each), and emits the $t_i$ nonzeros it finds ($D_T$ each):
\begin{equation}
    \text{dense}  = \textstyle\sum_i \bigl[\, c_{\text{row}} + c^{d}_{\text{flop}} f_i + c_{\text{scan}} N + D_T\, t_i \,\bigr]. \qquad\text{(Eq.~P2)}
    \label{app-eq:dense-cost}
\end{equation}

\paragraph{Sparse workspace.}
The kernel initialises the row and performs the same $f_i$ multiply--adds ($c^{s}_{\text{flop}}$ each, which includes checking whether the column has been touched).
For each of the $t_i$ distinct columns it marks the column and appends it to the touched list ($G_T$), and pays a per-entry overhead for sorting and emitting the list ($S_T$).
The list is sorted by insertion sort, which costs one shift per inversion ($c_{\text{inv}}$):
\begin{equation}
    \text{sparse} = \textstyle\sum_i \bigl[\, c_{\text{row}} + c^{s}_{\text{flop}} f_i + (G_T + S_T)\, t_i + c_{\text{inv}}\, \mathit{inv}_i \,\bigr]. \qquad\text{(Eq.~P3)}
    \label{app-eq:sparse-cost}
\end{equation}
Insertion sort is used, and priced by inversions rather than as $t \log t$, because the touched list is the concatenation of sorted rows of $B$, so it is often close to sorted.

\paragraph{The decision.}
Only the sign of the difference matters.
With $F = \sum_i f_i$, $T = \sum_i t_i$ and $I = \sum_i \mathit{inv}_i$, subtracting Eq.~\ref{app-eq:sparse-cost} from Eq.~\ref{app-eq:dense-cost} cancels $c_{\text{row}}$ and gives
\begin{equation}
    \Delta = c_{\text{scan}} R N - \bigl[(G_T + S_T - D_T)\,T + c_{\text{inv}} I\bigr] + (c^{d}_{\text{flop}} - c^{s}_{\text{flop}})\,F . \qquad\text{(Eqs.~P4--P5)}
    \label{app-eq:spgemm-rule}
\end{equation}
COAST picks the dense workspace when $\Delta < 0$.
The dense workspace pays for the size of the matrix, $RN$; the sparse workspace pays for the number of output nonzeros, $T$, and their disorder, $I$.

\subsection{Matrix Sums}
\label{app-sec:sums-cost}

\paragraph{Two operands.}
The paper states the sum costs for $C = A + B$ of two sorted $R \times N$ matrices.
For row $i$, let $a_i$ and $b_i$ be the numbers of nonzeros in row $i$ of $A$ and $B$, $s_i = a_i + b_i$ the total number of input nonzeros in the row, and $u_i$ the number of nonzeros in row $i$ of $C$.
Let $\mathit{runs}_i$ be the number of maximal runs of consecutive occupied columns in row $i$ of $C$, $\mathit{inv}_i$ the inversions of the sparse workspace's touched list, and $\mathit{flip}_i$ the number of times, over the output entries in order, that an operand switches between holding and not holding the current column.

\paragraph{Dense workspace.}
The kernel initialises and scans the row as for products, performs one addition per input nonzero ($c^{d}_{\text{flop}} s_i$) and emits $u_i$ nonzeros.
The scan's branch on whether a cell is occupied is predictable within a run of occupied or empty cells and mispredicts at the start of each run, so each run costs $c_{\text{run}}$, roughly one mispredicted branch:
\begin{equation}
    \text{dense}=\textstyle\sum_i \bigl[\,c_{\text{row}}+c_{\text{scan}}N+c^{d}_{\text{flop}} s_i+D_T u_i+c_{\text{run}}\, \mathit{runs}_i \,\bigr]. \qquad\text{(Eq.~P6)}
    \label{app-eq:dense-add-cost}
\end{equation}

\paragraph{Sparse workspace.}
The kernel performs one addition per input nonzero, touches each of the $u_i$ output columns once, and sorts the touched list, which consists of two sorted runs, the row of $A$ followed by the new columns of the row of $B$, by insertion sort:
\begin{equation}
    \text{sparse}=\textstyle\sum_i \bigl[\,c_{\text{row}}+c^{s}_{\text{flop}} s_i +G_T u_i+c_{\text{inv}}\, \mathit{inv}_i \,\bigr]. \qquad\text{(Eq.~P7)}
    \label{app-eq:sparse-add-cost}
\end{equation}

\paragraph{Merge.}
The merge keeps one cursor per operand.
For each of the $u_i$ output entries it makes two tests per cursor, one to find the smallest column and one to advance the cursors that hold it, so $4$ tests for two operands, plus $2$ tests to start the row; it advances a cursor once per input nonzero; and every switch of an operand between holding and not holding the current column mispredicts a branch:
\begin{equation}
    \text{merge} = \textstyle\sum_i \bigl[\,c_{\text{kcmp}}\,(4\,u_i + 2) + c_{\text{kadv}}\, s_i + c_{\text{flip}}\, \mathit{flip}_i \,\bigr]. \qquad\text{(Eq.~P8)}
    \label{app-eq:merge-add-cost}
\end{equation}

\paragraph{Fused sums of $m$ operands.}
The sum guard (Section~P5.3, and Section~\ref{app:sum-guard} below) prices fused sums $C = A_1 + \dots + A_m$, for which the same equations hold with three changes.
First, $s_i = \sum_t a_{t,i}$, where $a_{t,i}$ is the number of nonzeros in row $i$ of $A_t$.
Second, the sparse workspace's touched list consists of $m$ sorted runs, one per operand, so $\mathit{inv}_i$ counts inversions across all of them.
Third, the merge tests all $m$ cursors twice per output entry and $m$ times to start the row:
\begin{equation}
    \text{merge}_m = \textstyle\sum_i \bigl[\,c_{\text{kcmp}}(m)\,(2m\,u_i + m) + c_{\text{kadv}}\, s_i + c_{\text{flip}}\, \mathit{flip}_i \,\bigr],
    \label{eq:merge-m-cost}
\end{equation}
which is Eq.~\ref{app-eq:merge-add-cost} when $m = 2$.
The constant $c_{\text{kcmp}}(m)$ depends on $m$ and is measured for each $m$ from 2 to 16.
The dense and sparse costs keep the form of Eqs.~\ref{app-eq:dense-add-cost} and~\ref{app-eq:sparse-add-cost}.

\paragraph{Live merge.}
For $m$ operands, a live merge, which tests only the cursors of operands that still have entries in the row, becomes worthwhile.
Let $\mathit{lscan}_i$ be the number of live cursors summed over the output entries.
Its cost has the same form:
\begin{equation}
    \text{live merge} = \textstyle\sum_i \bigl[\, c_{\text{linit}}\, m + c_{\text{lscan}}\, \mathit{lscan}_i + c_{\text{ladv}}\, s_i + c_{\text{lout}}\, u_i + c_{\text{lflip}}\, \mathit{flip}_i \,\bigr],
    \label{eq:live-merge-cost}
\end{equation}
where $c_{\text{linit}}$ is the per-operand cost of starting a row, $c_{\text{lscan}}$ of testing one live cursor, $c_{\text{ladv}}$ of advancing a cursor, $c_{\text{lout}}$ of emitting an entry, and $c_{\text{lflip}}$ of a switch.

\paragraph{The decision.}
COAST compares the candidates pairwise: each pairwise difference is obtained by subtracting two of the cost equations, summed over rows, and the cheapest candidate is chosen.

\section{Bounds Used by Tier 1}
\label{app:bounds}

Fix an output row $i$ of $C = A \times B$. Let $S_X(i)$ be the set of columns where row $i$ of $X$ has a nonzero, $b_j = |S_B(j)|$, and count a position as nonzero if anything is written to it, even if the contributions cancel. Each row of $B$ is sorted by column when it is loaded.

\paragraph{Distinct columns.} Row $i$ of $C$ is the union of the rows of $B$ selected by row $i$ of $A$, so
\begin{equation}
  t_i = \Bigl|\bigcup_{j \in S_A(i)} S_B(j)\Bigr| \;\le\; \sum_{j \in S_A(i)} b_j = f_i ,
  \label{eq:ci-lt-fi}
\end{equation}
and $t_i \le N$ since a row has $N$ columns. The union contains each of its sets, so $t_i \ge \max_{j \in S_A(i)} b_j$. Equality in Eq.~\ref{eq:ci-lt-fi} holds exactly when the selected rows share no columns.

\paragraph{Inversions.} A list of $t$ distinct entries has at most $t(t-1)/2$ inversions. Since $t_i \le u_i = \min(f_i, N)$, $\mathit{inv}_i \le u_i(u_i - 1)/2$. If $|S_A(i)| = 1$, the touched list is one row of $B$, which is sorted, so $\mathit{inv}_i = 0$.

\paragraph{Totals.} An empty row of $A$ has $f_i = t_i = \mathit{inv}_i = 0$, and every bound above is $0$ there too. Summing over the rows,
\begin{gather*}
  \textstyle\sum_i \max_{j \in S_A(i)} b_j \;\le\; T \;\le\; \sum_i \min(f_i, N), \\
  \textstyle 0 \;\le\; I \;\le\; \sum_{i \,:\, |S_A(i)| \ge 2} u_i(u_i-1)/2 .
\end{gather*}
One pass over the nonzeros of $A$, reading the row pointers of $B$, gives $f_i$, $\max_j b_j$ and $|S_A(i)|$ for every row. It therefore gives $F$ exactly and all four ends.

\paragraph{Interval for $\Delta$.} Write $\Delta$ (Eq.~\ref{app-eq:spgemm-rule}) as
\[
  \Delta = \alpha + \beta_T T + \beta_I I ,
\]
where $\alpha$ collects the terms in $RN$ and $F$, $\beta_T = D_T - G_T - S_T$ and $\beta_I = -c_{\text{inv}}$. Each constant is taken at the cache regime of its own kernel's working set (Section~P4.3), so once $R$, $N$ and $F$ are known, $\alpha$, $\beta_T$ and $\beta_I$ are numbers. A count can appear in both kernels' costs; $T$ appears as $D_T T$ in the dense cost and as $(G_T + S_T)T$ in the sparse one. The gate adds such terms first, so each count enters once, with its net coefficient. Bounding the two terms separately would also give a valid interval, but a wider one.

$\Delta$ is affine in $(T, I)$, so its minimum and maximum over the box $[T_{\text{lo}}, T_{\text{hi}}] \times [I_{\text{lo}}, I_{\text{hi}}]$ are at corners. Each coefficient picks its own corner:
\begin{align*}
  \Delta_{\text{lo}} &= \alpha + \min(\beta_T T_{\text{lo}}, \beta_T T_{\text{hi}}) + \min(\beta_I I_{\text{lo}}, \beta_I I_{\text{hi}}), \\
  \Delta_{\text{hi}} &= \alpha + \max(\beta_T T_{\text{lo}}, \beta_T T_{\text{hi}}) + \max(\beta_I I_{\text{lo}}, \beta_I I_{\text{hi}}).
\end{align*}
A positive coefficient takes its count's lower end for the minimum and its upper end for the maximum; a negative coefficient takes the reverse. $\beta_I$ is negative. The sign of $\beta_T$ depends on the constants and on the two working sets' regimes, so the gate does not assume it.

The box contains every feasible $(T, I)$, but not every point of the box is feasible: $I \le \sum_i t_i(t_i-1)/2$ ties the two counts. The interval can therefore be wider than the range $\Delta$ can actually take. This can only make tier 1 pass a decision on to tier 2; it never makes tier 1 choose wrongly. The gate picks the dense workspace if $\Delta_{\text{hi}} < 0$, the sparse one if $\Delta_{\text{lo}} > 0$ (or $\Delta_{\text{lo}} = \Delta_{\text{hi}} = 0$), and otherwise moves on to tier 2. Tier 1 runs only on products that tier 0 did not settle: a product whose operands have fewer than 1024 nonzeros in total takes the sparse workspace at tier 0 (Section~P5.1.1).

The same rule covers every gate COAST generates. A cost difference is a sum of terms, each a constant times known quantities times at most one count that tier 1 only bounds. Grouping the terms by that count gives one net coefficient per count, and each count then takes the end its coefficient's sign selects. The sum guard (Section~\ref{app:sum-guard}) uses this with five bounded counts.

\section{The Sampled Estimates}
\label{app:sampling}

The product guard and the chain guard sample rows differently. The product guard draws rows with replacement (Section~\ref{app:product-sampling}). The chain guard includes each row independently (Section~\ref{app:chain-sampling}).

\subsection{Products}
\label{app:product-sampling}

\paragraph{Sampler.} The guard draws rows independently and with replacement; each draw picks row $i$ with probability $p_i = f_i / F$. It symbolically executes each drawn row (Section~P5.1.3) and records $f_i$, $t_i$ and $\mathit{inv}_i$. It stops as soon as the symbolically executed work $\sum_d f_d$ reaches the budget $B$: $5\%$ of $F$ (Section~P5.1.3), clamped to $[256, 2^{20}]$, i.e.\ $B = \min\bigl(\max(0.05F, 256), 2^{20}\bigr)$. If $F \le B$ it symbolically executes every nonempty row instead, and $T$ and $I$ are exact. The draws use a fixed seed, so the guard makes the same decision on the same input.

\paragraph{One draw is unbiased.} Let $x_i$ be $t_i$ or $\mathit{inv}_i$, $X = \sum_i x_i$, and $y_i = x_i / f_i$. A row with $f_i = 0$ is never drawn and has $x_i = 0$. For one draw $d$,
\[
  \E\bigl[F y_d\bigr] = \sum_{i \,:\, f_i > 0} \frac{f_i}{F} \cdot F \frac{x_i}{f_i} = X .
\]
So the mean of a fixed number $n$ of draws, $\hat X = (F/n) \sum_{d=1}^{n} y_d$, is unbiased. This is the Hansen--Hurwitz estimator, and Eq.~P9 is its form. Its variance is $\bigl(F \sum_i x_i^2 / f_i - X^2\bigr)/n$, which is zero when $x_i / f_i$ is the same for every row. Because $0 < t_i / f_i \le 1$ (Eq.~\ref{eq:ci-lt-fi}), sampling in proportion to $f_i$ suits $t_i$.

\paragraph{The stopping rule.} The guard does not fix $n$. It divides by the number of draws $n$ it made before the budget was reached, and $n$ depends on which rows were drawn: rows with large $f_i$ end the sampling sooner. $\hat X$ is then not exactly unbiased, only asymptotically unbiased. For example, with two rows, $f = (1, 3)$, $x = (1, 0)$ and $B = 3$, $\E \hat X = 9/16$ while $X = 1$. By Wald's identity, $\E\bigl[\sum_{d \le n} F y_d\bigr] = \E[n]\,X$, so dividing by $\E[n]$ would be unbiased, but $\E[n]$ is not known. $\hat X$ is a ratio estimator: since $n \ge B / \max_i f_i$, the strong law of large numbers gives $\hat X \to X$ as the number of draws grows, and the bias vanishes with it. The guard makes no correction for this bias.

\subsection{Chains}
\label{app:chain-sampling}

Let $Y = A_0 A_1 \cdots A_k$ be a chain of $m = k+1$ matrices, written $A^{(0)} \cdots A^{(m-1)}$ in Section~P5.2, so it has $k = m-1$ products. Stage $s \in \{0, \dots, k-1\}$ computes row $i$ of $A_0 \cdots A_{s+1}$. For row $i$ let $f_{s,i}$ and $t_{s,i}$ be stage $s$'s multiply--adds and distinct columns. Capitals denote sums over rows.

\paragraph{Path counts.} For a row $j$ of factor $A_r$, $1 \le r \le k$, let
\begin{align*}
  P_k(j) &= |S_{A_k}(j)|, \\
  P_r(j) &= \textstyle\sum_{c \in S_{A_r}(j)} \bigl(1 + P_{r+1}(c)\bigr) \qquad (r < k),
\end{align*}
and let $p_i = \sum_{j \in S_{A_0}(i)} P_1(j)$. Unrolling the recursion, $p_i = \sum_s q_{s,i}$, where $q_{s,i}$ is the number of paths $i \to j_1 \to \dots \to j_{s+2}$ through nonzeros of $A_0, \dots, A_{s+1}$. This is stage $s$'s work on row $i$ if no partial sums are merged. Merging only removes repeated columns, so $f_{s,i} \le q_{s,i}$ and
\[
  \textstyle \sum_s f_{s,i} \;\le\; p_i .
\]
The guard computes $P_r$ lazily from the rows of $A_0$ and stores each value, so each row of each factor is evaluated at most once per call, and a row no path reaches is never read. The values are those of one backward pass per factor. The cost is at most $\sum_{r=0}^{k} \mathrm{nnz}(A_r)$. Path counts are only computed for chains that tier 0 did not settle: if the chain's operands have fewer than 1024 nonzeros in total, every stage takes the sparse workspace and nothing is sampled (Section~P5.2.1).

\paragraph{Sampler.} Row $i$ is included independently with probability $\pi_i = \min(1, c\,p_i)$. The constant $c$ is chosen so that the expected path count of the symbolically executed rows, $\sum_i \pi_i p_i$, is $5\%$ of $\sum_i p_i$. If that gives fewer than $\min(16, R')$ expected rows, where $R'$ is the number of rows with $p_i > 0$, $c$ is raised until $\sum_i \pi_i$ reaches it. If every row would then be expected, every row is taken with $\pi_i = 1$ and the totals are exact.

\paragraph{Estimator.} For a row quantity $x_i$ the guard uses the Horvitz--Thompson estimate
\[
  \hat X = \sum_{i \text{ sampled}} \frac{x_i}{\pi_i} .
\]
It is unbiased, $\E \hat X = \sum_i \pi_i \cdot x_i / \pi_i = X$, with variance $\sum_i (1 - \pi_i)\, x_i^2 / \pi_i$. Rows with $\pi_i = 1$ contribute no variance. Because each stage's work on row $i$ is at most $p_i$, sampling in proportion to $p_i$ puts the samples where the variance would otherwise be. The guard applies it to $F_s$, $T_s$ and the final stage's inversions.

\paragraph{The final stage's inversions.} A dense stage hands its row on in column order and a sparse stage in first-touch order. Only the final stage sorts its row, and only if it is sparse. The order of the list it sorts depends on the last dense stage before it. Let $h = 0$ if no stage before the final one is dense, and $h = d + 1$ if that stage is $d \in \{0, \dots, k-2\}$. Every stage after $d$ is then sparse. For a sampled row the guard
\begin{enumerate}
  \item symbolically executes every stage as sparse, giving $f_{s,i}$ and $t_{s,i}$, which do not depend on the order of the lists, and the final list for $h = 0$;
  \item for each $d = 0, \dots, k-2$, sorts stage $d$'s list, symbolically executes stages $d+1, \dots, k-1$ from it as sparse, and takes the final list for $h = d + 1$.
\end{enumerate}
It counts the inversions $\mathit{inv}^{(h)}_i$ of each of the $k$ final lists. A letter vector whose final stage is sparse is priced with $\hat I^{(h)}$ for its own $h$. One whose final stage is dense has no inversion term.

\paragraph{Passes per row.} Step 1 makes $k$ stage passes and step 2 makes $\sum_{d=0}^{k-2} (k - 1 - d) = k(k-1)/2$, so a sampled row costs $k(k+1)/2$ stage passes and $k - 1$ sorts. This grows quadratically in $k$, while the number of letter vectors, one workspace per product, is $2^k = 2^{m-1}$. At run time $k \le 4$.

\paragraph{Counting inversions by sampling positions.} Let $\ell$ be a list of $n$ distinct columns and $\mathit{inv}(\ell) = \sum_{p < q} \mathbf{1}[\ell_p > \ell_q]$. If $n \le 32$ the guard counts $\mathit{inv}(\ell)$ exactly. Otherwise it draws a uniformly random set $Q$ of $m = 32$ positions, counts the inversions of the subsequence $(\ell_q)_{q \in Q}$, and multiplies by $n(n-1) / \bigl(m(m-1)\bigr)$. Each pair of positions lies in $Q$ with probability $m(m-1) / \bigl(n(n-1)\bigr)$, so the scaled count has expectation $\mathit{inv}(\ell)$. It is an incomplete U-statistic: the fraction of inverted pairs among the $m$ sampled positions estimates the fraction among all $n$ positions. The positions are drawn from a random stream separate from the row sample. By the tower property, the Horvitz--Thompson total with these per-row estimates is still unbiased: $\E \sum_i \mathbf{1}[i \text{ sampled}]\, \hat x_i / \pi_i = \sum_i \pi_i\, \E[\hat x_i] / \pi_i = X$.

\paragraph{Pricing.} Each letter vector's cost is the sum of its stages' declared costs on $R$, the stage widths $N_s$, $\hat F_s$, $\hat T_s$ and $\hat I^{(h)}$. Every constant is taken at the cache regime of the whole kernel's working set. The guard picks the cheapest vector.

\section{The Merge Shortcut for Small Sums}
\label{app:sum-dominance}

Tier 0 of the sum guard takes the merge for a sum of $m \le K$ operands without running tiers 1 and 2 (Section~P5.3.1). The threshold $K$ is found by the microbenchmark suite on each machine, on the emitted kernels.

\paragraph{Calibration sums.} The calibration uses 36 synthetic sums of $8192 \times 8192$ CSR matrices: $m \in \{2, 3, 4, 5, 6, 8\}$, a mean of $2$, $8$ or $32$ entries per operand row, and two kinds of overlap. Independent operands are random matrices whose nonzeros fall in uniformly random positions, independently of each other. Related operands are all derived from one shared random base matrix of the same kind: each keeps each entry of the base with probability $0.8$. Neither the size nor the seed is used in the evaluation.

\paragraph{What is timed.} Each sum is compiled four times, with the kernel forced to the merge, the live merge, the sparse workspace and the dense workspace. Each is timed over five launches, and its time is the median. Only the kernel is timed.

\paragraph{The 5\% rule.} $K$ is the largest $m$ in the grid such that, on every calibration sum with at most $m$ operands, the merge takes at most $1.05$ times the time of the fastest of the four kernels; a loss below 5\% is less than the cost of running tier 1 on such a sum. The search goes up the grid and stops at the first $m$ that fails. $K = 0$ if $m = 2$ already fails, and then every sum runs tier 1. On our machines the calibration gives $K = 3$ (Fig.~P4).

\paragraph{Storage.} $K$ is written as one more constant, \texttt{sum\_merge\_k\_max}, in the machine's table of primitives. The compiler reads it from there and emits it into the generated sum guard.

\paragraph{Without a measured $K$.} If the table has no measured $K$, the compiler derives one from the declared costs instead. For each $m$ it checks, one output row at a time, whether the merge's cost is below each other kernel's at every point of the feasible box: $u \in [\lceil s/m \rceil, \min(s, N)]$, $\mathit{inv} \in [0, u(u-1)/2]$, $\mathit{flip} \in [\min(m, 2s), 2s]$, $\mathit{lscan} \in [u, mu]$, $\mathit{runs} \in [1, u]$, with every operand live. A sum's cost is the sum of its rows' costs, so a per-row result covers every sum. The check is made for $s = \mathrm{round}(2^{e/2}) \le mN$ and $N \in \{2^{10}, 2^{16}, 2^{20}\}$, using the method of Section~\ref{app:bounds}. $K$ is the largest $m$ such that the check holds for every $m' \le m$. This fallback is conservative: because the live merge is cheaper on the shortest rows, it gives $K = 0$ with our constants, so every sum runs tier 1.

\section{The Sum Guard}
\label{app:sum-guard}

Consider $C = A_1 + \dots + A_m$ with $R \times N$ CSR operands (written $A^{(1)}, \dots, A^{(m)}$ in the paper). For row $i$, let $a_{t,i}$ be the number of nonzeros in row $i$ of $A_t$, $s_i = \sum_t a_{t,i}$, $u_i$ the number of nonzeros in row $i$ of $C$, and $\mathit{live}_i$ the number of operands whose row $i$ is nonempty. The other counts are:
\begin{itemize}
  \item $\mathit{inv}_i$, the inversions of the sparse workspace's touched list. That list holds the columns of $A_1$'s row, then the new columns of $A_2$'s row, and so on.
  \item $\mathit{runs}_i$, the maximal runs of consecutive columns in row $i$ of $C$.
  \item $\mathit{flip}_i$, the number of times, over the $u_i$ output entries in order, that an operand switches between holding and not holding the current column. Every operand starts as not holding.
  \item $\mathit{lscan}_i$, the live cursors summed over the output entries, which only the live merge uses.
\end{itemize}
The candidates' costs are Eqs.~\ref{app-eq:dense-add-cost}, \ref{app-eq:sparse-add-cost}, \ref{eq:merge-m-cost} and~\ref{eq:live-merge-cost}, in their $m$-operand form (Section~\ref{app-sec:sums-cost}). Capitals denote sums over rows ($S$, $U$, $I$, $\mathit{Runs}$, $\mathit{Flip}$, $\mathit{Lscan}$, $\mathit{Live}$), and $n_t = \mathrm{nnz}(A_t)$, so $S = \sum_t n_t$. A CSC sum is handled the same way, with columns in place of rows.

\subsection{Tier 1}
\label{app:sum-tier1}

Tier 1 runs if tier 0 did not take the merge. It reads only $R$, $N$, $m$ and the $n_t$, the last entries of the operands' row pointers. $S$ is then exact. Each other count gets a per-row bound and a bound on its total.

\begin{itemize}
  \item $\max_t a_{t,i} \le u_i \le \min(s_i, N)$. The union contains each input row, and has at most $s_i$ entries and at most $N$ columns. Summing, and using $\sum_i \max_t a_{t,i} \ge \sum_i a_{t,i} = n_t$ for every $t$,
  \[
    \max_t n_t \;\le\; U \;\le\; U_{\text{hi}} = \min(S, RN).
  \]
  \item $\sum_t \lceil n_t / N \rceil \le \mathit{Live} \le \min(mR, S)$. Operand $t$ needs at least $\lceil n_t / N \rceil$ nonempty rows, since a row holds at most $N$ entries.
  \item $\mathit{live}_i \le \mathit{flip}_i \le 2 s_i$. Each live operand switches to holding at least once. It switches to holding at most once per entry it has, and switches back at most as often. Hence $\sum_t \lceil n_t / N \rceil \le \mathit{Flip} \le 2S$.
  \item $u_i \le \mathit{lscan}_i \le \mathit{live}_i\, u_i$. At least one cursor is live at each output entry, and at most $\mathit{live}_i \le m$ are. Hence $\max_t n_t \le U \le \mathit{Lscan} \le m\, U_{\text{hi}}$. This is the same box the fallback of Section~\ref{app:sum-dominance} uses, with every operand live.
  \item $0 \le \mathit{inv}_i \le u_i(u_i - 1)/2$, and $\mathit{inv}_i = 0$ if $\mathit{live}_i = 1$, since the touched list is then one sorted row. Every $u_i \le \min(N, S)$, so $\sum_i u_i(u_i-1)/2 \le U_{\text{hi}} \bigl(\min(N, S) - 1\bigr)/2$. Hence $0 \le I \le U_{\text{hi}} (\min(N, S) - 1)/2$, and $I = 0$ if $m = 1$.
  \item $\min(\max_t a_{t,i}, 1) \le \mathit{runs}_i \le u_i$. A nonempty row has at least one run, and each run holds at least one entry. Hence $1 \le \mathit{Runs} \le U_{\text{hi}}$ when $S > 0$.
\end{itemize}
The bound on $U$ is the one given in Section~P5.3.2. If $S = 0$ the guard takes the merge.

\paragraph{Pruning.} Each candidate's cost (Eqs.~\ref{app-eq:dense-add-cost}, \ref{app-eq:sparse-add-cost}, \ref{eq:merge-m-cost} and~\ref{eq:live-merge-cost}) is a sum of constants times counts. Each constant is taken at the cache regime of its kernel's working set: $8N$ bytes for the dense workspace, $12N$ for the sparse one, and none for the two merges. The merge's comparison constant $c_{\text{kcmp}}(m)$ is measured for each $m$ from 2 to 16. With our constants every term is nonnegative, so each cost is nondecreasing in every count. Its lowest value over the box is at the lower ends of all the counts, and its highest at the upper ends. The guard drops a kernel when its lowest cost is above the smallest highest cost of any candidate. If only one kernel remains, the guard takes it (Section~P5.3.2). If some constant were negative, the costs would not be monotone and the guard would skip pruning.

\paragraph{Uniform rows.} If more than one kernel remains, the guard prices the survivors as if every row had the same length: it sets $a_{t,i} = n_t / R$ for every $i$, applies the per-row estimates of Section~\ref{app:sum-tier2} to that row, and multiplies by $R$. It then picks a candidate: the merge if pruning kept it, otherwise the cheapest survivor at these counts. If its estimated cost is less than $10$ times the modelled cost of tier 2's first step, the guard takes it. That modelled cost is
\[
  g = g_{\text{pass}}\, R\, m + \min(R, 256)\,(g_{\text{row}} + g_{\text{rowk}}\, m),
\]
with $g_{\text{pass}} = 0.25$\,ns, $g_{\text{row}} = 4.34$\,ns and $g_{\text{rowk}} = 3.0$\,ns. Unlike the primitives, these three constants and $c_{\text{sym}}$ below are not microbenchmarked; they are fitted to timings of the guard itself. The first term is one pass over the $m$ row pointers. The second is the estimates of up to 256 rows.

\subsection{Tier 2}
\label{app:sum-tier2}

\paragraph{Estimates for one row.} Assume each operand places the $a_{t,i}$ nonzeros of its row $i$ uniformly at random among the $N$ columns, independently of the other operands. Under this assumption the guard estimates each count of row $i$ from the $a_{t,i}$ alone:
\begin{itemize}
  \item $\hat u_i = \max\bigl(\max_t a_{t,i},\; N\bigl(1 - \prod_{t=1}^{m} (1 - a_{t,i}/N)\bigr)\bigr)$. A column is empty in row $i$ of $C$ if and only if it is empty in every input row. The product is the probability of that, so $N(1 - \prod_t \cdots)$ is the expected number of filled columns. The maximum only enforces the bound of tier 1.
  \item $\widehat{\mathit{runs}}_i = \hat u_i (N - \hat u_i + 1)/N$. The union of independent uniform rows is itself uniform given its size $u$. A run starts at column $c$ when $c$ is filled and $c - 1$ is not, or $c$ is the first column. That has probability $u/N$ for the first column and $u(N-u)/\bigl(N(N-1)\bigr)$ for each of the other $N - 1$. Summing gives $u(N-u+1)/N$.
  \item $\widehat{\mathit{lscan}}_i = \sum_{t \,:\, a_{t,i} > 0} \min\bigl(\hat u_i,\; (\hat u_i + 1)\, a_{t,i} / (a_{t,i} + 1)\bigr)$. Operand $t$'s cursor is live from the first output entry up to its own last entry. Given the union, its $a_{t,i}$ entries are a uniform subset of the $u$ output positions. The largest of $a$ uniform positions out of $u$ has expectation $a(u+1)/(a+1)$.
  \item $\widehat{\mathit{flip}}_i = \sum_{t \,:\, a_{t,i} > 0} \bigl(1 + 2a_{t,i}(1 - a_{t,i}/\hat u_i)\bigr)$. With $a$ hits at uniform positions among $u$, two consecutive output entries differ in whether operand $t$ holds the column with probability $2a(u-a)/\bigl(u(u-1)\bigr)$. There are $u - 1$ such pairs, giving $2a(1 - a/u)$. The first entry switches the operand to holding with probability $a/u$. The guard counts that first switch as certain, so the estimate is high by at most one per live operand.
  \item $\widehat{\mathit{inv}}_i = \bigl((\sum_t \nu_t)^2 - \sum_t \nu_t^2\bigr)/4$, where $\nu_t = a_{t,i} \prod_{t' < t} (1 - a_{t',i}/N)$. The touched list is $m$ sorted runs, one per operand, and run $t$ holds the columns of $A_t$'s row that no earlier operand has. Each of those columns is new with probability $\prod_{t' < t}(1 - a_{t',i}/N)$, so $\nu_t$ is the expected length of run $t$. A run has no inversions inside it. Two different runs are disjoint and placed independently, so each pair across them is inverted with probability $1/2$. Summing $\nu_s \nu_t / 2$ over pairs $s < t$ gives the formula. The guard uses the expected run lengths in place of the random ones. Note that $\sum_t \nu_t = N\bigl(1 - \prod_t (1 - a_{t,i}/N)\bigr)$.
  \item $s_i$ and $\mathit{live}_i$ are exact.
\end{itemize}
In simulation, on rows drawn under this assumption, the estimates of $u_i$, $\mathit{inv}_i$, $\mathit{runs}_i$ and $\mathit{lscan}_i$ agree with the exact counts' means, and the estimate of $\mathit{flip}_i$ is a few percent high, as the bias above predicts.

\paragraph{Rows read.} Tier 2 first reads every row's $s_i$, $m$ pointer differences per row. A row with $s_i \ge 8 S / R$ is heavy. If $R > 256$ and there are at most $128$ heavy rows, the heavy rows are read exactly, and the rest are read at $256$ minus the number of heavy rows evenly spaced positions. Otherwise $\min(R, 256)$ evenly spaced rows are read. The guard sums the per-row estimates of the heavy rows, and adds the sums over the other rows read scaled by $(S - S_{\text{heavy}}) / \sum_{\text{light read}} s_i$. It prices the survivors of tier 1 at these totals and picks the cheapest.

\paragraph{Probe.} The assumption ignores overlap between operands, so the guard then corrects the totals with an exact symbolic execution of a few rows. The budget is $\min\bigl(512,\, b\bigr)$ input entries, where $b = \text{cost}/(10\, c_{\text{sym}})$, cost is the picked kernel's estimated cost, and $c_{\text{sym}} = 12$\,ns per symbolically executed entry, fitted like $g$. The probe runs if the budget is at least $32$. It draws, with replacement and with probability proportional to $s_i$, among the rows read above with $s_i \le b$, and symbolically executes each drawn row's merge. This gives the exact $u_i$, $\mathit{flip}_i$, $\mathit{lscan}_i$ and $\mathit{runs}_i$, and $\mathit{inv}_i$ from a Fenwick tree over the touched list. It stops when the drawn rows' $s_i$ reach the budget. Each total is then multiplied by the ratio of the exact count to the estimate, both summed over the drawn rows. The guard prices the survivors again and returns the cheapest.

\section{Earlier Compile-Time Signals}
\label{app:static}

Before the guards of Section~P5, COAST decided at compile time from statistics of the inputs' row and column counts, and estimated those statistics for intermediates. We record those signals here. The compiler still uses them for a product whose operand is an intermediate estimated at compile time (Section~\ref{app:estimation}).

\subsection{The Flops-Based Sort Cost $W$}
Take $f \log_2 f$ as the cost of sorting $f$ items, and define
\begin{equation}
  W = \frac{\sum_i f_i \log_2 \max(f_i, 2)}{R \cdot N}.
  \label{eq:w}
\end{equation}
The $\max(f, 2)$ only stops rows with zero or one entries contributing negative or zero work. Read literally, $W > 1$ says sorting costs more than scanning. The flops $f_i$ stand in for $t_i$: they are exact and cheap, and $t_i \le f_i$ (Eq.~\ref{eq:ci-lt-fi}).

\subsection{The Saturation Signal}
A row of $C$ can never hold more than $N$ distinct columns, but its flops grow with every row of $B$ it combines. When a row approaches full, $W$ inflates and wrongly favours the dense workspace. To detect this, COAST estimated $t_i$ directly. If the selected rows place their nonzeros independently of one another and every column is equally likely to be filled (Section~\ref{app:estimation}), then row $j$ misses a given column with probability $1 - b_j/N$, and
\begin{equation}
  \hat{t}_i = N\Bigl(1 - \prod_{j \in S_A(i)}
      \underbrace{\bigl(1 - b_j/N\bigr)}_{\text{row $j$ misses $c$}}
    \Bigr),
  \qquad
  \mathit{sat} = \max_i \frac{\hat{t}_i}{N} .
  \label{eq:sat}
\end{equation}
The static rule chose the dense workspace when $W \ge \tau(\mathit{sat})$, with $\tau = 1.85$ if $\mathit{sat} \ge 0.989$ and $0.353$ otherwise, fitted by minimising mean regret over a training corpus. We found later that $\mathit{sat}$ mostly detects \emph{presortedness}: rows whose touched lists are close to sorted, which the inversion count of Eq.~\ref{app-eq:sparse-cost} now prices directly.

\subsection{The Special Case $A \times A$}
When both operands are the same matrix, the rows of $A$ with many nonzeros are both the rows that combine many rows of the second operand and the rows that are combined, so the flops overcount distinct output columns far more than for unrelated operands. For this case the static rule used
\begin{equation}
  \hat{C}_w =
  \frac{\sum_i |A_i|^2}{\sum_i |A_i|} \cdot \frac{\mathrm{nnz}(B)}{K},
  \label{eq:chat}
\end{equation}
and chose the dense workspace when $\hat{C}_w > 591.8$. $\hat C_w$ does not scale with $N$, and on whole matrices it failed badly (webbase-1M, 377$\times$). The sort-work quantity of Eq.~\ref{app-eq:spgemm-rule} needs no special case for $A \times A$.

\subsection{Estimating Intermediates}
\label{app:estimation}

When a product's left operand is an intermediate and the data is only available at compile time, its row and column counts must be estimated. We use the following notation. Let $X$ be an $R \times N$ matrix, $S_X(i) \subseteq \{1,\dots,N\}$ the set of columns where row $i$ of $X$ has a nonzero, $x_i = |S_X(i)|$, and $\kappa^X_k$ the number of nonzeros in column $k$. Estimated quantities carry a hat.

\paragraph{Assumptions.}
\begin{itemize}
    \item[(U)] \textit{Uniform placement.} Within a row, every column is equally likely to have a nonzero: $\PROB(c \in S_X(i)) = x_i/N$.
    \item[(I)] \textit{Independence.} Whether column $c$ is filled in one operand says nothing about whether it is filled in another. For a product $AB$, the same holds for different rows of $B$.
    \item[(D)] \textit{Draws.} For products $AB$ whose left operand is an intermediate, row $i$ of $A$ is made up of $a_i$ i.i.d.\ draws from the columns of $A$, each with probability $p_j = \kappa^A_j / \mathrm{nnz}(A)$.
\end{itemize}

\paragraph{Count by columns.} $|S_X(i)| = \sum_{c=1}^N \mathbf{1}[c \in S_X(i)]$, so by (U)
\begin{equation}
    \E|S_X(i)| = \sum_{c=1}^N \PROB(c \in S_X(i)) = N\,\PROB(c \in S_X(i)).
    \label{eq:nnz-row}
\end{equation}

\paragraph{Sums.} For $C = A_1 + \dots + A_m$, column $c$ of row $i$ is empty if and only if it is empty in every operand, so by (U) and (I)
\begin{equation}
  \hat u_i = N\Bigl(1 - \prod_{t=1}^{m} \bigl(1 - a_{t,i}/N\bigr)\Bigr).
  \label{eq:est-sum}
\end{equation}

\paragraph{Element-wise products.} For $C = A_1 \odot \dots \odot A_m$, column $c$ is filled if and only if it is filled in every operand, so $\hat u_i = N \prod_{t=1}^{m} a_{t,i}/N$. An element-wise function $f(A)$ is applied to stored entries only, so $\hat u_i = a_i$.

\paragraph{Products with a known left operand.} Row $i$ of $C$ is the union of the rows of $B$ selected by row $i$ of $A$, so the sum rule applied to those rows gives Eq.~\ref{eq:sat}'s $\hat t_i$.

\paragraph{Products with an intermediate left operand.} By (D), a single draw misses column $c$ with probability
\begin{equation}
    \sum_j p_j \bigl(1 - b_j/N\bigr) = 1 - \frac{\mu}{N}, \qquad
    \mu = \sum_j p_j\, b_j ,
    \label{eq:int-left-miss-c}
\end{equation}
and since the $a_i$ draws are independent,
\begin{equation}
  \hat t_i = N\Bigl(1 - \bigl(1 - \mu/N\bigr)^{a_i}\Bigr).
  \label{eq:est-intermediate}
\end{equation}
$\mu$ is the typical length of a partner row: the average length of a row of $B$ weighted by how often $A$ selects it. If $a_i \mu \ll N$ then $\hat t_i \approx a_i \mu$; if $a_i \mu \gg N$ the row saturates and $\hat t_i \approx N$. Each draw adds $b_j$ flops with expectation $\mu$, so $\E f_i = a_i \mu$.

\paragraph{Repeated draws.} The $a_i$ draws $J_1, \dots, J_{a_i}$ can pick the same row of $B$ more than once. Row $i$ of $C$ is the union of the distinct rows drawn, so by (U) and (I), given the draws, column $c$ is missed with probability $\prod_{j \in \{J_1, \dots, J_{a_i}\}} (1 - b_j/N)$, one factor per distinct row. Eq.~\ref{eq:est-intermediate} instead keeps one factor per draw, $\prod_{d=1}^{a_i} (1 - b_{J_d}/N)$, whose expectation over the draws is $(1 - \mu/N)^{a_i}$ by Eq.~\ref{eq:int-left-miss-c}. Every factor lies in $[0, 1]$, so the product over all draws is at most the product over distinct rows. Taking expectations, $(1 - \mu/N)^{a_i}$ is at most the probability that $c$ is missed, and so $\hat t_i \ge \E|S_C(i)|$: Eq.~\ref{eq:est-intermediate} is an upper bound on the expectation. The two agree when no row is drawn twice, in particular when $a_i \le 1$.

\paragraph{Column counts.} The compiler also estimates column counts, which a later product needs for its $p_j$. For a product, by (U) applied to the columns of $B$, row $j$ of $B$ has column $c$ with probability $\kappa^B_c / K$. Row $i$ of $C$ misses column $c$ if all $a_i$ draws do, so
\[
  \hat\kappa^C_c = \sum_i \Bigl(1 - \bigl(1 - \kappa^B_c / K\bigr)^{a_i}\Bigr).
\]
To cost $O(N)$ per group of rows rather than $O(RN)$, rows with the same $\mathrm{round}(4 \log_2(1 + a_i))$ are grouped and use their group's mean $a_i$. For sums and element-wise products, the column counts follow the rules above with rows and columns exchanged. In every case the column counts are finally rescaled so that they add up to the sum of the estimated row counts.

\paragraph{Use.} On an estimated operand, $W$ and $\mathit{sat}$ are computed with $\E f_i = a_i\mu$ in place of $f_i$ and Eq.~\ref{eq:est-intermediate} in place of Eq.~\ref{eq:sat}, and $\hat C_w$ with the estimated row counts.

\end{document}